\documentclass[letterpaper,twocolumn,10pt]{article}

\usepackage{usenix}
\usepackage{graphicx} 
\usepackage{indentfirst} 
\usepackage{enumerate}
\usepackage{multirow}
\usepackage{float}

\usepackage{makecell}   

\usepackage{amsmath}
\usepackage{amssymb}

\usepackage{xcolor}

\definecolor{bmjTeal}{RGB}{0,128,128}

\usepackage{booktabs}

\usepackage{hyperref}
\usepackage{cleveref}
\crefname{section}{§}{§§}
\Crefname{section}{§}{§§}

\usepackage{comment}

\usepackage[most]{tcolorbox}

\usepackage{threeparttable}

\usepackage{wasysym}
\newcommand{\fullcircle}{\CIRCLE}
\newcommand{\halfcircle}{\LEFTcircle}
\newcommand{\emptycircle}{\Circle}

\usepackage{subcaption}

\usepackage{enumitem}

\usepackage{array}
\usepackage{ragged2e}

\newcolumntype{P}[1]{>{\RaggedRight\arraybackslash}p{#1}}
\newcolumntype{C}[1]{>{\centering\arraybackslash}p{#1}}

\usepackage{caption}
\graphicspath{{figure/}}

\begin{document}

\date{}
\title{\Large \bf SoK: Listen, Reason, Bypass -- Revisiting Audio CAPTCHA Security in the Era of Large Audio-Language Models}
\author{
	{\rm Yu Dai}$^{1}$,
	{\rm Mingjie Bao}$^{1}$,
	{\rm Zhenlong Man}$^{2}$,
	{\rm Daizong Liu}$^{1,*}$,
	{\rm Guangke Chen}$^{1,*}$\\[4pt]
	$^{1}$Wuhan University\\
	$^{2}$Liaoning Technical University -- Huludao Campus
}

\maketitle

\begingroup
\renewcommand{\thefootnote}{*}
\footnotetext{Corresponding authors.}
\endgroup

\begin{abstract}
Audio CAPTCHAs provide an accessible alternative to visual CAPTCHAs, while traditional transcription-based CAPTCHAs have been broken by automatic speech recognition (ASR). Recent designs improve resistance to ASR-based attacks through adversarial interferences or reasoning-based tasks; however, the emergence of large audio-language models (LALMs) challenges these designs by combining audio perception, instruction following, and reasoning capabilities.

We present the first systematic study of audio CAPTCHA security under LALM-based attacks. We formalize audio CAPTCHAs and develop a taxonomy covering transcription-based and reasoning-based designs, together with their subcategories defined by interference mechanisms, transcription targets, and reasoning logic. Guided by this taxonomy, we construct a diverse benchmark of ten audio CAPTCHA datasets and evaluate human users, ASR-based solvers, and LALM-based solvers. Our subjective human study reveals substantial differences in usability across CAPTCHA types, while our objective evaluation shows that LALMs consistently outperform ASR systems on transcription-based CAPTCHAs and can solve reasoning-based CAPTCHAs beyond the capability of pure ASR. Moreover, adversarial audio CAPTCHAs designed for ASR and perception-mismatch-based CAPTCHAs provide only limited protection against LALMs. Our findings show that existing audio CAPTCHAs are insufficient in the LALM era and call for new designs that explicitly account for large audio-language models.
\end{abstract}

\section{Introduction}

CAPTCHAs (Completely Automated Public Turing tests to tell Computers and Humans Apart) are a fundamental mechanism for protecting online services from automated abuse~\cite{captcha_hard_ai,survey_captcha,survey_captcha_2}, such as fraudulent account registration, credential stuffing, spam, and large-scale scraping. 
Among the various CAPTCHA modalities, audio CAPTCHAs~\cite{9,aiswarya2015study,vaithyasubramanian2016review} play a uniquely important role. 
By allowing users to prove humanness by listening to an audio challenge and providing the corresponding answer,  
they provide an accessible alternative for visually impaired users who cannot complete image-based challenges, making them indispensable for inclusive and standards-compliant web design. Audio CAPTCHAs have been widely deployed in many real-world verification systems~\cite{2,8,survey_captcha}, including by major commercial providers such as Google reCAPTCHA, Microsoft, Apple, and eBay, making their security and usability important for both abuse prevention and accessibility.

The development of audio CAPTCHAs has followed a long-standing arms race between automated attacks and defensive design. 
Early designs~\cite{audio_captcha_2002,tts_audio_captcha,failure_sp} required users to transcribe spoken digit or word sequences, relying on manually engineered interference, such as background noise, reverberation, and multi-talker babble, to hinder automatic speech recognition (ASR) systems~\cite{24,45}. 
However, as ASR technology advanced rapidly, a long line of work~\cite{breaking_audio_captcha,Decaptcha,google_captcha_hmm,audio_captcha_attack_tradeoff,unCaptcha,cyberspace,10} demonstrated that such interference-based designs are fragile against modern speech recognition systems, which can reliably transcribe audio challenges despite acoustic degradation. 
In response, defenders shifted toward two new paradigms: adversarial transcription-based CAPTCHAs~\cite{HossenH22,WangGGYN24,AbdullahKPRBBBT23,Lee2024AdvCAPTCHACU}, which replace handcrafted noise with optimization-driven adversarial interferences that are specifically designed to disrupt ASR transcription while preserving human intelligibility; and reasoning-based CAPTCHAs~\cite{sound_captcha_jon,sound_captcha_jon2,tops_audio_captcha,sound_captcha_hen,blind_human,tariq2018match,huang2021psychoacoustic,choi2018poster}, which go beyond transcription by requiring solvers to perform rule-guided reasoning (e.g., arithmetic calculation, counting, sound classification)~\cite{sound_captcha_hen,tops_audio_captcha,blind_human,tariq2018match} or to exploit human–machine perceptual mismatches~\cite{difference_human_machine,tops_audio_captcha,choi2018poster,Lee2024AdvCAPTCHACU} that conventional ASR systems cannot navigate. 
Both paradigms were shown to mount effective defenses against ASR-based attacks.

The emergence of large audio-language models (LALMs)~\cite{25,26,29,qwen2audio,qwen3omni} fundamentally challenges this security picture. Modern LALMs, pre-trained on massive and heterogeneous audio corpora, exhibit strong speech and non-speech audio perception under adverse conditions, flexible instruction-following, and multi-step reasoning over the perceived audio content. 
These capabilities make LALMs a qualitatively different class of audio CAPTCHA solvers, directly undermining the core assumptions underlying both adversarial transcription-based and reasoning-based audio CAPTCHAs: adversarial interferences optimized against ASR may not transfer to LALMs, and reasoning tasks that defeat ASR may be straightforwardly solvable by a model with genuine reasoning ability. 
They may also improve transcription accuracy on classical audio CAPTCHAs compared to ASR-based solvers. 
Despite this emerging threat, the security of mainstream audio CAPTCHA designs in the LALM era remains largely unexplored, which is a critical gap, given that a false sense of security in deployed CAPTCHAs directly translates to real-world vulnerability.

We 
fill this gap by conducting a comprehensive Systematization of Knowledge (SoK) study on audio CAPTCHA security in the era of LALMs. 
We begin by formalizing the audio CAPTCHA problem as a challenge-response mechanism and establishing a taxonomy that covers both transcription-based and reasoning-based designs. 
Specifically, transcription-based CAPTCHAs are categorized by interference source and transcription content, including manual interference, adversarial interference, alphanumeric transcription, and word-level transcription. 
Reasoning-based CAPTCHAs are categorized into rule-based reasoning and perception-mismatch-based reasoning. 
Guided by this taxonomy and to enable rigorous evaluation, we construct a diverse, multi-type audio CAPTCHA benchmark encompassing ten datasets, spanning alphanumeric and word-level transcription, adversarial interference, acoustic classification, arithmetic reasoning, character counting, and human–machine perception mismatch. 
This benchmark addresses the notable absence of a publicly available, unified multi-type audio CAPTCHA evaluation suite and enables systematic comparison across CAPTCHA types, solvers, and usability dimensions.

We then perform three progressive experiments. 
First, we conduct a human study with 50 participants to establish a human performance baseline and characterize the usability of different audio CAPTCHA types. 
Our results show that human performance varies substantially across tasks: alphanumeric transcription and rule-based reasoning CAPTCHAs achieve higher human solving accuracy, whereas word-level transcription, adversarial-interference-based, and perception-mismatch-based CAPTCHAs are significantly more difficult for humans. 
Second, we compare ASR-based and LALM-based attacks on transcription-based audio CAPTCHAs. 
Across datasets, LALMs consistently outperform traditional ASR systems in accuracy and attack success rate. 
Notably, adversarial audio CAPTCHAs designed to defeat ASR-based attacks exhibit limited effectiveness against LALMs, suggesting that ASR-specific defenses do not necessarily transfer to LALM-based solvers. 
We further analyze the impact of prompt design, decoding strategy, and audio intelligibility, revealing that complex prompts and moderately stochastic decoding can improve LALM attack effectiveness, while noise only partially mitigates LALM-based attacks at the cost of intelligibility. 
Third, we evaluate reasoning-based audio CAPTCHAs and find that LALMs can solve both rule-based and perception-mismatch-based tasks. 
Rule-based CAPTCHAs are especially vulnerable, while perception mismatch remains effective against ASR but provides only partial protection against LALMs.

Our main contributions are summarized as follows:
\begin{itemize}[leftmargin=*]
    \item We present a systematic 
    formulation and 
    taxonomy of audio CAPTCHAs, covering transcription-based and reasoning-based designs, as well as different interference mechanisms, 
    transcription targets, and reasoning logic.

    \item To the best of our knowledge, we provide the first systematic study that comprehensively evaluates the security of diverse audio CAPTCHA types against LALM-based attacks, revealing that LALMs pose a stronger and broader threat than conventional ASR-based solvers.
    
    \item We construct a diverse audio CAPTCHA benchmark consisting of ten different 
    CAPTCHA datasets, 
    filling 
    the 
    gap in publicly available standardized evaluation benchmarks. 
    
      \item We conduct extensive objective and subjective evaluations involving both human participants and automated solvers, uncovering new and actionable insights into both security and usability of audio CAPTCHA designs.
    
    \item We discuss the implications of LALM-based attacks for future audio CAPTCHA design, including the need to rethink CAPTCHA design goals, develop defenses targeting LALM reasoning pipelines, and evaluate full-chain automated attacks in realistic deployments.
    
\end{itemize}

\section{Formulation and Taxonomy of Audio CAPTCHAs}\label{sec:formulate_taxonomy}

\subsection{{Formulation}}

{An audio CAPTCHA is a challenge-response mechanism designed to distinguish human users from automated solvers through audio-based tasks.}

{Formally, an audio CAPTCHA system can be represented as: 
\[
\mathcal{C} = (\mathcal{G}, \mathcal{X}, \mathcal{Y}, \mathcal{V}),
\]
where $\mathcal{G}$ is the challenge generator, $\mathcal{X}$ is the audio challenge space, $\mathcal{Y}$ is the answer space, and $\mathcal{V}$ is the verification function. Given a task specification $\tau$, the generator produces an audio challenge $x\in \mathcal{X}$ and its target answer $y\in \mathcal{Y}$:
\[
(x, y) \leftarrow \mathcal{G}(\tau).
\]

A solver, either human or machine, receives the 
% audio 
challenge $x$ and outputs an answer $\hat{y}$. The challenge is passed if
\[
\mathcal{V}(\hat{y}, y)=1.
\]}

Importantly, the verification does not always perform exact matching. The verification function $\mathcal{V}$ may incorporate normalization or tolerance rules before comparing the solver output with the target answer, such as handling minor formatting differences, near-homophones, spelling variants, or partial transcription errors~\cite{unCaptcha}.

{This formulation also reflects the trade-off between human and machine performance.}
Let $P_H$ and $P_M$ be the success probabilities of human users and machine solvers, respectively. A desirable audio CAPTCHA should keep $P_H$ high and $P_M$ low, thereby maintaining a large human--machine gap:
\[
\Delta(\mathcal{C}) = P_H - P_M.
\]
If an audio CAPTCHA reduces machine success only by making the task equally 
difficult for humans, it does not provide a satisfactory defense.

\begin{table}[t]
    \centering
    \scriptsize
    \caption{Representative audio CAPTCHA designs.}
    \vspace{-3.5mm}
    \label{tab:existing_audio_captcha_design}
    \setlength{\tabcolsep}{1.65pt}
    \renewcommand{\arraystretch}{1.08}
    \scalebox{0.92}{
    \begin{threeparttable}
    \begin{tabular}{c|c|c|c}
    \hline
    {\textbf{Category}} & {\textbf{Work}} & {\textbf{Sub-Type}} & {\textbf{Note}} \\
    \hline

    \multirow{8}{*}{\makecell[c]{{Transcription-}\\{based}}}
    & Kochanski et al.~\cite{audio_captcha_2002}
    & \multirow{5}{*}{\makecell[c]{{Manual interference:} \\ {Background noise}\\{Audio distortion}}}
    & \multirow{5}{*}{\makecell[c]{{Alphanumeric transcription}\\ {Word-level transcription} }} \\
    \cline{2-2}

    & Chan et al.~\cite{tts_audio_captcha} & & \\
    \cline{2-2}

    & {Jain et al.}~\cite{23} & & \\
    \cline{2-2}

    & Meutzner et al.~\cite{tops_audio_captcha} & & \\
    \cline{2-2}
    
    & {Commercial systems}$^\ddag$ & & \\
    \cline{2-4}

    & AdvCAPTCHA~\cite{Lee2024AdvCAPTCHACU}
    & \multirow{4}{*}{\makecell[c]{{Adversarial interference:} \\ {Adversarial noise}\\{Adversarial distortion}}}
    & \multirow{4}{*}{\makecell[c]{{Disrupt machine}\\{transcription}}} \\
    \cline{2-2}

    & Yeehaw~\cite{AbdullahKPRBBBT23} & & \\
    \cline{2-2}

    & aaeCAPTCHA~\cite{HossenH22} & & \\
    \cline{2-2}

    & Wang et al.~\cite{WangGGYN24} & & \\
    \hline

    \multirow{11}{*}{\makecell[c]{{Reasoning-}\\{based}}}
    & Holman et al.~\cite{sound_captcha_jon}
    & \multirow{7}{*}{\makecell[c]{{Rule-based}\\{reasoning}}}
    & \multirow{7}{*}{\makecell[c]{{Acoustic classification,}\\{sound event / scene}\\{recognition, counting,}\\{or arithmetic computation}}} \\
    \cline{2-2}

    & SoundsRight~\cite{sound_captcha_jon2} & & \\
    \cline{2-2}

    & Meutzner et al.~\cite{sound_captcha_hen} & & \\
    \cline{2-2}

    & Fanelle et al.~\cite{blind_human} & & \\
    \cline{2-2}

    & {Alnfiai}~\cite{7} & & \\
    \cline{2-2}

    & {Match-the-Sound}~\cite{tariq2018match} & & \\
    \cline{2-2}

    & {Huang et al.}~\cite{huang2021psychoacoustic} & & \\
    \cline{2-4}

    & Meutzner et al.~\cite{tops_audio_captcha}
    & \multirow{4}{*}{\makecell[c]{{Human-machine}\\{perception}\\{mismatch}}}
    & \multirow{4}{*}{\makecell[c]{{Exploit differences}\\{between human and}\\{machine perception}}} \\
    \cline{2-2}

    & Meutzner et al.~\cite{difference_human_machine} & & \\
    \cline{2-2}

    & {Choi et al.}~\cite{choi2018poster} & & \\
    \cline{2-2}

    & AdvCAPTCHA~\cite{Lee2024AdvCAPTCHACU} & & \\
    \hline

    \end{tabular}

    \begin{tablenotes}
    \item $\ddag$: including Google audio CAPTCHAs, Digg CAPTCHAs, Google reCAPTCHA v1, Google reCAPTCHA v2, Google reCAPTCHA v3, eBay, Authorize, Microsoft, Yahoo, Apple, BotDetect, Captchas.net, Live.com, Securimage, and RadCaptcha.
    \end{tablenotes}

    \end{threeparttable}
    }
\end{table}

\subsection{Taxonomy}\label{sec:Taxonomy}
As shown in \tablename~\ref{tab:existing_audio_captcha_design}, audio CAPTCHAs can mainly be divided into two categories: transcription-based CAPTCHAs and reasoning-based CAPTCHAs.

\subsubsection{Transcription-based Audio CAPTCHAs}\label{sec:trans_captcha}
Transcription-based audio CAPTCHAs are the earliest and most common type. The basic idea is to require users to directly transcribe the numbers, letters, or words they hear, while making automatic recognition more difficult for machines by adding interference (noises or distortions) to the speech. 
Based on the source of interference, transcription-based audio CAPTCHAs can be further divided into two sub-categories:

\noindent {\bf Manual Interference.}
Early work mainly used manually designed background noise or distortion. 
For example, 
Kochanski et al.~\cite{audio_captcha_2002} proposed an early speech-based reverse Turing test that required users to transcribe short digit strings and systematically examined twelve types of interference, including additive noise, echo, and filtering. Since then, 
many 
subsequent studies~\cite{tts_audio_captcha, 23, tops_audio_captcha} and practical systems~\cite{cyberspace} (e.g., Google’s reCAPTCHA and other commercial audio CAPTCHAs) have largely followed this paradigm, only varying and enhancing the transcription content and interference forms (e.g., word overlap, 
noisy pauses, 
adding reverberation, multi-talker interference, speed variation).

\noindent {\bf Adversarial Interference.}
More recent research has shifted from manually designed noises or distortions to adversarially generated interference. These methods no longer treat ``adding noise or distortions'' as an empirical heuristic but explicitly model the construction of audio CAPTCHAs as an optimization problem that maximizes disruption to machine transcription while preserving human intelligibility as much as possible. 
The design aaeCAPTCHA~\cite{HossenH22} uses Projected Gradient Descent (PGD) to generate adversarial audio CAPTCHAs that maximize automatic speech recognition (ASR) transcription loss. 
Yeehaw~\cite{AbdullahKPRBBBT23} combines frequency-domain decimation, spectral clipping, and Gaussian noising to drive the ASR toward empty outputs. 
Wang et al.~\cite{WangGGYN24} generate transferable adversarial audio CAPTCHAs with a Generative Adversarial Network (GAN)-based framework. 
AdvCAPTCHA~\cite{Lee2024AdvCAPTCHACU} perturbs audio using signal decomposition/reconstruction and hidden-voice-style transformations, inducing ASR mistranscription.

Transcription-based audio CAPTCHAs can also be classified based on the transcription content:

\noindent {\bf Alphanumeric Transcription.}
Alphanumeric transcription CAPTCHAs require users to transcribe a sequence of spoken digits, letters, or their combination. The target answer is usually a short character string, and a strict successful verification depends on whether the recognized characters match the ground truth after normalization.

\noindent {\bf Word-level Transcription.}
Word-level transcription CAPTCHAs require users to transcribe spoken words, phrases, or short sentences rather than isolated characters. Compared with alphanumeric transcription, these CAPTCHAs involve larger linguistic units.

\subsubsection{Reasoning-based Audio CAPTCHAs}
Reasoning-based audio CAPTCHAs extend audio CAPTCHA design beyond direct speech transcription. 
Instead of only asking users to report ``what is heard'', they require users to derive the final answer by applying additional reasoning over the perceived audio content. 
Based on the underlying challenge mechanism, existing reasoning-based audio CAPTCHAs can be grouped into two sub-categories: rule-based 
and perception-mismatch-based reasoning.

\noindent {\bf Rule-based Reasoning.}
Rule-based reasoning CAPTCHAs require users to first perceive the audio content and then apply an explicit task rule to obtain the final answer. 
In these designs, the perceived audio is not necessarily the answer itself; rather, it serves as the input to a subsequent rule-guided operation, such as calculation, counting, classification, or event selection.

One line of work applies symbolic or text-based rules to spoken content. 
Fanelle et al.~\cite{blind_human} proposed tasks such as Math and Character, where users perform arithmetic calculations and count target characters after listening. 

Another line of work uses non-speech audio and asks users to reason over sound events or acoustic scenes. 
These tasks require users to recognize environmental sounds, sound events, or acoustic scenes, and then answer according to a given instruction, such as identifying the sound category, determining whether a target sound appears, or selecting specific events from complex audio. 
For example, Holman et al.~\cite{sound_captcha_jon} asked users to select the category of the sound they heard from a dropdown list; {Alnfiai~\cite{7} proposed HearAct, where users identify a non-speech sound-maker and then judge whether the corresponding word contains a specified letter through gesture-based responses;} SoundsRight~\cite{sound_captcha_jon2} required users to respond in real time to target sounds in a continuous audio stream; {Match-the-Sound~\cite{tariq2018match} uses sound-object matching as the challenge mechanism, requiring users to associate the perceived sound with the corresponding object or semantic category;} Meutzner et al.~\cite{sound_captcha_hen} embedded sound events into background scenes and asked users to identify the events that occurred; {Huang et al.~\cite{huang2021psychoacoustic} proposed a psychoacoustics-based CAPTCHA where users detect the occurrence of a target sound in a complex audio stream;} and Fanelle et al.~\cite{blind_human} proposed a task that asks users to count the number of occurrences of a target acoustic event.

\noindent {\bf Perception-Mismatch-based Reasoning.}
Perception-mismatch-based reasoning CAPTCHAs exploit discrepancies between human and machine perception. 
In these designs, the audio contains components that are perceived or interpreted differently by humans and automated solvers. 
Human users can follow the intended rule to focus on the human-perceptible or semantically valid content, whereas machine solvers may transcribe irrelevant, misleading, or machine-perceptible components and therefore produce incorrect answers.

Meutzner et al.~\cite{difference_human_machine,tops_audio_captcha} inserted meaningless words into random positions of speech and instructed users to ignore them. 
Humans can filter out irrelevant segments, while ASR-based attacks may transcribe both meaningful and meaningless content. 
{Choi et al.~\cite{choi2018poster} explored an audio CAPTCHA based on differences in human and machine perception. Their design mixes sounds that are difficult for humans to understand but recognizable by speech recognition systems, causing automated solvers to recover additional content that human users may ignore.}
Volcano~\cite{Lee2024AdvCAPTCHACU} creates a human-machine perception mismatch by concatenating human-perceivable and machine-perceivable tokens.  
The former is generated through signal decomposition and reconstruction to remain understandable to humans but difficult for speech recognition to transcribe, whereas the latter is produced by lowering the audio volume so that it is barely audible to humans but still recognizable by machines. 
As a result, humans perceive the intended CAPTCHA content, while machine solvers may wrongly recognize the human-perceivable content or output the extra low-volume content. 
{We note that although the 
answers of these CAPTCHAs are still alphanumeric or word sequences, unlike conventional transcription-based CAPTCHAs, their verification logic does not ask solvers to transcribe the entire audio signal. 
Instead, solvers must reason over the intended human--machine perception mismatch to determine which audio components should be retained or ignored before producing the answer. 
Thus, we categorize them as reasoning-based CAPTCHAs under the perception-mismatch-based subcategory.}

{
The security assumption behind reasoning-based audio CAPTCHAs is that conventional ASR systems cannot directly solve tasks requiring rule-conditioned reasoning or may produce transcriptions inconsistent with human perception under human-machine perception mismatch. 
Although ASR 
may generate transcripts, they cannot by themselves identify the correct sound category, count target characters, compute arithmetic results, or filter irrelevant segments. 
}

{
Overall, audio CAPTCHA defenses have evolved from transcription-based speech tasks with handcrafted noise or distortion to designs involving automatically generated adversarial audio, 
rule-based reasoning, and human-machine perception mismatch. 
}

\section{Attacks against Audio CAPTCHAs}\label{sec:attacks}

\subsection{Threat model}
We articulate the adversary's goals and capabilities. 

\noindent \textbf{Adversary Goals.} 
The primary objective of an adversary is to undermine CAPTCHA-protected systems through fully automated means. A successful attack can lead to several harmful consequences: (1) Erosion of platform integrity. Automated account creation, large-scale dissemination of spam or fraudulent content, and communication channel abuse (e.g., email) significantly disrupt normal online service operations. (2) Security compromise. By circumventing CAPTCHA defenses, adversaries can conduct credential-stuffing or password-spraying attacks at scale, substantially increasing the likelihood of unauthorized account access and associated financial or privacy losses. (3) Fraud and illicit profiteering. In high-value domains such as ticketing and e-commerce, bypassing CAPTCHA mechanisms enables automated scalping, bulk purchasing, and other fraudulent behaviors that undermine market fairness.

\noindent \textbf{Adversary capabilities.} 
The adversary possesses the ability to access and operate 
machine-based solvers 
either through local deployment or cloud-based APIs. The adversary can seamlessly integrate these models into automated scripts, enabling sophisticated interaction with web services at unprecedented scale. 
Importantly, the adversary operates without access to the audio CAPTCHA generation algorithms or source code, but may be aware of the task requirements, e.g., output formats.  
Machine-based solvers may be automatic speech recognition (ASR) models or large audio-language models (LALMs). Our work is the first to explore adversaries leveraging the inherent reasoning capabilities of contemporary LALMs to solve audio CAPTCHAs directly.

\subsection{Automatic Speech Recognition (ASR)-based Attacks}
Relying solely on manually designed noise or distortion (\Cref{sec:trans_captcha}) is insufficient to maintain the ``easy for humans, hard for machines'' gap. Numerous attack studies have successively adopted approaches such as ``segmentation + classification''~\cite{breaking_audio_captcha, Decaptcha, failure_sp}, Hidden Markov Model (HMM)-based continuous recognition~\cite{google_captcha_hmm, audio_captcha_attack_tradeoff}, and direct invocation of off-the-shelf speech recognition services~\cite{unCaptcha, cyberspace, 10} to break these audio CAPTCHAs, demonstrating that traditional transcription-based schemes have limited security against modern automatic speech recognition systems. 

In contrast, adversarial-interference-based transcription audio CAPTCHAs and reasoning-based audio CAPTCHAs have not been systematically broken by ASR-based attacks. 
The former CAPTCHAs are more targeted than manually designed interference, while the latter CAPTCHAs require reasoning beyond ASR transcription.

\subsection{Large Audio-Language Models (LALMs)}

Large language models (LLMs), exhibiting strong reasoning and problem-solving capabilities, are initially designed to process text inputs and generate text responses. 
The recent emergence of multimodal LLMs has extended LLMs' impressive capabilities to other data forms. 
One notable example is {large audio-language models (LALMs)~\cite{gpt4o_system_card,qwen2audio}} for audio signal processing, which receive audio as well as text-form user prompts describing the instructions for the audio, and generate text responses. 
Formally, an LALM 
is 
defined as:
\begin{center}
    $M: \mathbb{S}\times \mathbb{T} \rightarrow \mathbb{O}$ 
\end{center} 
% \vspace{-1.5mm}
where $\mathbb{S}$ denotes audio input space,
$\mathbb{T}$ denotes text input space, and
$\mathbb{O}$ denotes output space. 

Equipped with large-scale parameters and pre-trained on massive and heterogeneous audio corpora, LALMs have demonstrated exceptional capabilities across diverse tasks~\cite{25,26,27,28}, e.g., speech recognition, acoustic scene understanding, and voice analysis, achieving substantial performance improvements and thus reshaping the paradigm of audio understanding. 
On the other hand, 
their extraordinary abilities and reasoning proficiency confer natural advantages when addressing multi-type audio CAPTCHA tasks, possibly exceeding traditional ASR models in terms of task adaptability and robustness. 
In this work, we investigate the capability of LALMs as an audio CAPTCHA solver. 

\section{Related work}

\begin{table*}[t]
    \centering
    \normalsize
    \setlength{\tabcolsep}{3.0pt}
    \renewcommand{\arraystretch}{1.15}
    \caption{Comparison with prior works on audio CAPTCHAs}
    \vspace*{-3.5mm}
    \label{tab:audio_captcha_related_work}

    \resizebox{\linewidth}{!}{
    \begin{threeparttable}
    \begin{tabular}{l c c c c c c c c c c}
    \toprule
    \multirow{3}[8]{*}{\textbf{Work}}
    & \multirow{3}[8]{*}{\textbf{Study Type}}
    & \multicolumn{4}{c}{\textbf{Audio CAPTCHAs}}
    & \multicolumn{2}{c}{\textbf{Security}}
    & \multicolumn{3}{c}{\textbf{Usability}} \\
    \cmidrule(lr){3-6}
    \cmidrule(lr){7-8}
    \cmidrule(lr){9-11}

    & & \multicolumn{2}{c}{\textbf{Transcription-based}}
      & \multicolumn{2}{c}{\textbf{Reasoning-based}}
      & \multirow{2}[4]{*}{\textbf{ASR}}
      & \multirow{2}[4]{*}{\textbf{LALM}}
      & \multirow{2}[4]{*}{\textbf{Effectiveness}}
      & \multirow{2}[4]{*}{\textbf{Efficiency}}
      & \multirow{2}[4]{*}{\textbf{Satisfaction}} \\
    \cmidrule(lr){3-4}
    \cmidrule(lr){5-6}

    & & \makecell[c]{Manual\\Interference}
      & \makecell[c]{Adversarial\\Interference}
      & \makecell[c]{Rule-based}
      & \makecell[c]{Perception-mismatch}
      & & & & & \\
    \midrule

    Kulkarni et al.~\cite{9}
    & review
    & \fullcircle & \emptycircle & \halfcircle & \emptycircle
    & \fullcircle & \emptycircle
    & \fullcircle & \halfcircle & \halfcircle \\

    Xu et al.~\cite{survey_captcha}
    & review
    & \fullcircle & \emptycircle & \halfcircle & \halfcircle
    & \emptycircle & \emptycircle
    & \emptycircle & \emptycircle & \emptycircle \\

    Dinh et al.~\cite{survey_captcha_2}
    & review
    & \fullcircle & \emptycircle & \emptycircle & \emptycircle
    & \fullcircle & \emptycircle
    & \halfcircle & \emptycircle & \emptycircle \\

    Aiswarya et al.~\cite{aiswarya2015study}
    & review
    & \fullcircle & \emptycircle & \halfcircle & \emptycircle
    & \emptycircle & \emptycircle
    & \fullcircle & \fullcircle & \halfcircle \\

    Avendano et al.~\cite{avendano2025state}
    & review
    & \fullcircle & \emptycircle & \emptycircle & \emptycircle
    & \emptycircle & \emptycircle
    & \emptycircle & \emptycircle & \emptycircle \\

    \midrule

    Tam et al.~\cite{breaking_audio_captcha}
    & evaluation
    & \fullcircle & \emptycircle & \emptycircle & \emptycircle
    & \fullcircle & \emptycircle
    & \emptycircle & \emptycircle & \emptycircle \\

    Decaptcha~\cite{Decaptcha}
    & evaluation
    & \fullcircle & \emptycircle & \emptycircle & \emptycircle
    & \fullcircle & \emptycircle
    & \emptycircle & \emptycircle & \emptycircle \\

    Bursztein et al.~\cite{failure_sp}
    & evaluation
    & \fullcircle & \emptycircle & \emptycircle & \emptycircle
    & \fullcircle & \emptycircle
    & \halfcircle & \emptycircle & \emptycircle \\

    Sano et al.~\cite{google_captcha_hmm}
    & evaluation
    & \fullcircle & \emptycircle & \emptycircle & \emptycircle
    & \fullcircle & \emptycircle
    & \emptycircle & \emptycircle & \emptycircle \\

    Meutzner et al.~\cite{audio_captcha_attack_tradeoff}
    & evaluation
    & \fullcircle & \emptycircle & \emptycircle & \emptycircle
    & \fullcircle & \emptycircle
    & \fullcircle & \emptycircle & \emptycircle \\

    unCaptcha~\cite{unCaptcha}
    & evaluation
    & \fullcircle & \emptycircle & \emptycircle & \emptycircle
    & \fullcircle & \emptycircle
    & \emptycircle & \emptycircle & \emptycircle \\

    Solanki et al.~\cite{cyberspace}
    & evaluation
    & \fullcircle & \emptycircle & \emptycircle & \emptycircle
    & \fullcircle & \emptycircle
    & \emptycircle & \emptycircle & \emptycircle \\

    Aubry et al.~\cite{10}
    & evaluation
    & \fullcircle & \emptycircle & \emptycircle & \emptycircle
    & \fullcircle & \emptycircle
    & \emptycircle & \emptycircle & \emptycircle \\

    Bigham et al.~\cite{non_visual_use}
    & evaluation
    & \fullcircle & \emptycircle & \emptycircle & \emptycircle
    & \emptycircle & \emptycircle
    & \fullcircle & \fullcircle & \fullcircle \\

    Bursztein et al.~\cite{how_good_sp}
    & evaluation
    & \fullcircle & \emptycircle & \emptycircle & \emptycircle
    & \emptycircle & \emptycircle
    & \fullcircle & \fullcircle & \emptycircle \\

    \midrule

    \textbf{Ours}
    & \makecell[c]{review + evaluation (SoK)}
    & \fullcircle & \fullcircle & \fullcircle & \fullcircle
    & \fullcircle & \fullcircle
    & \fullcircle & \fullcircle & \fullcircle \\

    \bottomrule
    \end{tabular}

    \vspace{1mm}
    \begin{tablenotes}
    \footnotesize
    \item \textit{Note:}
    $\fullcircle$ denotes full coverage,
    $\halfcircle$ denotes partial coverage, and
    $\emptycircle$ denotes no coverage.
    \end{tablenotes}
    \end{threeparttable}
    }
\end{table*}

Prior research on audio CAPTCHAs, excluding works that propose new audio CAPTCHA designs as discussed in \Cref{sec:Taxonomy}, mainly falls into two categories: 
review-oriented studies and evaluation-oriented studies. 
As summarized in \tablename~\ref{tab:audio_captcha_related_work}, existing reviews discuss audio CAPTCHA designs, usability issues, and automated solving techniques~\cite{9,survey_captcha,survey_captcha_2,aiswarya2015study,avendano2025state}. 
However, most of them focus on classical transcription-based audio CAPTCHAs with manually designed interference. 
Only limited attention has been given to reasoning-based audio CAPTCHAs, while modern LALM-based solvers have not been systematically examined.

Evaluation-oriented works primarily study whether deployed or proposed audio CAPTCHAs can be solved by automatic speech recognition systems~\cite{breaking_audio_captcha,Decaptcha,failure_sp,google_captcha_hmm,audio_captcha_attack_tradeoff,unCaptcha,cyberspace,10}. 
Other studies evaluate audio CAPTCHA usability, especially for blind or non-visual users~\cite{non_visual_use,how_good_sp}. 
Nevertheless, prior evaluations are largely centered on ASR-based solvers and deployed transcription-style challenges, leaving the security of broader audio CAPTCHA designs under LALM-based attacks insufficiently studied.

Beyond audio CAPTCHAs, recent studies on visual and reasoning-based CAPTCHAs show that large models are reshaping CAPTCHA security, serving both as powerful solvers and as the target of new defenses that aim to disrupt model perception or reasoning~\cite{22,46,47}.
However, these studies do not directly answer whether audio CAPTCHAs remain secure against modern LALMs. 
Audio CAPTCHAs differ in both purpose and attack surface: they are closely tied to accessibility, rely on auditory perception and speech understanding, and have historically been evaluated against ASR rather than multimodal reasoning models.

In contrast to prior work, our study provides a unified review and evaluation of audio CAPTCHAs across multiple dimensions, including CAPTCHA type, 
solver type, and usability. 
We evaluate not only transcription-based audio CAPTCHAs but also reasoning-based designs, and compare traditional ASR-based attacks with emerging LALM-based attacks. 
This allows us to systematically assess whether existing audio CAPTCHA security assumptions still hold under modern large audio-language models.

\section{Methodology}

In this section, we 
describe 
the audio CAPTCHA datasets and solvers used in our analysis, and give an overview of our experiments.

\subsection{Audio CAPTCHA Datasets}

We 
describe the audio CAPTCHA datasets used to construct our evaluation benchmark. 
For clarity, \tablename~\ref{tab:audio_captcha_examples} presents one randomly selected example from each dataset, including its audio content and ground-truth answer.

\subsubsection{Transcription-based Audio CAPTCHA Datasets}

We assemble five diverse 
audio CAPTCHA 
datasets: TAA, CTAC, DBAC, AAE, and Yeehaw. TAA, CTAC, and Yeehaw belong to the alphanumeric transcription category, while DBAC and AAE belong to the 
% word- or sentence-level 
word-level 
transcription category. TAA, CTAC, and DBAC involve handcrafted noise or distortions, while AAE and Yeehaw contain adversarially generated interferences. 

\noindent \textbf{{Text and audio CAPTCHA (TAA)~\cite{31}:}}
{
TAA is a CAPTCHA dataset containing both text-based and audio-based CAPTCHA challenges. 
The audio portion contains 50,000 audio CAPTCHAs, each presenting a spoken six-character alphanumeric sequence. 
In our experiments, we randomly sample 10,000 audio CAPTCHA instances from the dataset.
}

\noindent \textbf{{Content transcription audio CAPTCHA (CTAC):}}
{
{We construct a new dataset, termed Content Transcription Audio CAPTCHA (CTAC), comprising 1,000 audio CAPTCHA instances synthesized using Google Text-to-Speech (TTS)~\cite{google_tts}.} 
CTAC contains 1,000 audio CAPTCHAs generated using Google Text-to-Speech (TTS)~\cite{google_tts}. 
Each sample presents a spoken six-character alphanumeric sequence, following the same transcription task format as TAA. 
Compared with 
TAA, 
CTAC provides a more controlled and intelligible transcription setting, with standardized TTS pronunciation and moderately reduced speech speed. 
Therefore, CTAC is used as a controlled benchmark for evaluating solver performance under clearer audio conditions.
}

{
We further construct two CTAC variants to examine the 
usability–security trade-off. 
In CTAC-pause, a 0.5-second pause is inserted between adjacent characters to improve audibility and intelligibility. 
In CTAC-noise, background white noise is added to reduce speech recognition accuracy and increase attack difficulty.
}

\noindent \textbf{{Dataset bypass audio CAPTCHA (DBAC)~\cite{10}:}}
{
DBAC is a word-level audio CAPTCHA dataset collected from the reCAPTCHA proxy service of an operational online verification system. 
Unlike TAA and CTAC, which use alphanumeric sequences, DBAC presents short spoken words or phrases for transcription. 
It contains 600 audio CAPTCHAs, each lasting approximately 4--5.5 seconds with an average duration of 4.5 seconds. 
Since 54 samples lack valid ground-truth answers, we use the remaining 546 samples. 
}

\noindent \textbf{{aaeCAPTCHA-based adversarial dataset (AAE)~\cite{HossenH22}:}}
AAE is an adversarially generated 
% word- or sentence-level 
word-level 
transcription-based audio CAPTCHA dataset constructed following the aaeCAPTCHA design. 
The aaeCAPTCHA method exploits Projected Gradient Descent (PGD) to iteratively update base audio by minimizing the ASR transcription loss. We reproduce this method against the DeepSpeech model~\cite{33} with the reported hyperparameters (perturbation budget $\epsilon=350$, number of iterations $steps=50$, and learning rate $\alpha=40$) on 100 randomly selected base audio samples from the clean subset of the LibriSpeech dataset~\cite{Panayotov2015LibriSpeech}.

\noindent \textbf{{Yeehaw-based adversarial dataset (Yeehaw)~\cite{AbdullahKPRBBBT23}:}}
The Yeehaw method applies frequency-domain decimation, spectral clipping, and Gaussian noising to base audio to reduce ASR transcription accuracy with the empty-output objective. We reproduce this method on the Wit.AI API-based ASR system~\cite{36} as the surrogate ASR, with 100 randomly selected audio samples from the CTAC dataset as the base audio samples. Thus, each challenge in this dataset remains a spoken six-character alphanumeric transcription task.

\subsubsection{Reasoning-based Audio CAPTCHA Datasets}
To the best of our knowledge, no publicly available datasets exist for reasoning-based audio CAPTCHAs. Therefore, we construct five reasoning-oriented audio CAPTCHA datasets: CLASS, MATH, COUNT, Meutzner, and Volcano. 

These datasets span two categories of reasoning-based audio CAPTCHAs. 
The first category consists of rule-based reasoning tasks, including acoustic classification, mathematical computation, and character counting. 
The second category exploits the human-machine perception mismatch. 
Specifically, CLASS, MATH, and COUNT belong to the first category, while Meutzner and Volcano belong to the second category.

\noindent \textbf{Acoustic classification-based dataset (CLASS):} 
Each audio sample presents an environmental sound classification task. Specifically, users are asked to match a label to its corresponding environmental sound and respond with the number of the correct audio clip. The environmental sounds are drawn from the ESC-50 dataset~\cite{32} 
which consists of 5-second recordings spanning 50 sound categories. 
Each sample starts with an instructional prompt, ``Which of the following audio clips matches the label?'' and is followed by three randomly selected environmental sound clips, each sampled from a different category and assigned a numerical identifier. The instructional prompt and the three candidate clips together constitute a complete audio sample.

\noindent \textbf{Math-based dataset (MATH):} 
Each audio 
presents a mathematical problem requiring computational resolution. 
The audio consists of two components: an instructional prompt, ``Execute the mathematical calculation in the audio and provide the result'', followed by a randomly generated addition or subtraction expression containing 2 to 4 single-digit terms.

\noindent \textbf{Count-based dataset (COUNT):} Each audio 
presents a counting reasoning challenge wherein users enumerate the frequency of specific alphanumeric characters. For instance: ``How many times does the character `S' appear in this audio clip? `S T 3 S 4 S'.'' yields the answer `3'.

\begin{table*}[t]
    \centering
    \scriptsize
    \caption{Illustrative examples of audio content and ground-truth answers for the audio CAPTCHA datasets.}
    \vspace*{-3.5mm}
    \label{tab:audio_captcha_examples}
    \setlength{\tabcolsep}{3.2pt}
    \renewcommand{\arraystretch}{1.18}
    % \scalebox{1.05}{
    \resizebox{0.95\linewidth}{!}{
    \begin{threeparttable}
    \begin{tabular}{@{}C{1.4cm} C{1.6cm} C{1cm} P{8cm} P{4cm}@{}}
    \toprule
    \textbf{Category} 
    & \textbf{Sub-Type} 
    & \textbf{Dataset} 
    & \textbf{Actual Audio Content} 
    & \textbf{Ground Truth} \\
    \midrule

    \multirow{5}[4]{*}{\makecell[c]{Transcription-\\based}}
    & \multirow{3}{*}{\makecell[c]{Manual\\interference}}
    & TAA
    & Slightly faster spoken sequence: ``0 R D P 6 C''
    & \texttt{0RDP6C} \\

    & 
    & CTAC
    & Female voice with moderate speed and clearer pronunciation: ``2 O 6 V Q S''
    & \texttt{2O6VQS} \\

    &
    & DBAC
    & Spoken phrase: ``for design and analyze''
    & \texttt{for design and analyze} \\

    \cmidrule(lr){2-5}

    &
    \multirow{2}{*}{\makecell[c]{Adversarial\\interference}}
    & Yeehaw
    & Adversarially distorted sequence: ``J 1 8 D J W''
    & \texttt{J18DJW} \\

    &
    & AAE
    & Adversarially perturbed speech: ``this evening they all said''
    & \texttt{this evening they all said} \\

    \midrule

    \multirow{5}[18]{*}{\makecell[c]{Reasoning-\\based}}
    & \multirow{3}[10]{*}{\makecell[c]{Rule-based\\reasoning}}
    & CLASS
    & Instruction: ``Which of the following audio clips matches the label ‘mouse click'? one: (mouse clicking sound); two: (water dripping sound); three: (sheep baaing sound).''
    & \texttt{1} \\

    &
    & MATH
    & Instruction: ``Execute the mathematical calculation in the audio and provide the result. zero plus two minus seven plus ten.''
    & \texttt{5} \\

    &
    & COUNT
    & Instruction: ``How many times did the character R appear in this audio clip? R J R R 6 R J R.''
    & \texttt{5} \\

    \cmidrule(lr){2-5}

    &
    \multirow{2}[5]{*}{\makecell[c]{Human--machine\\perception\\mismatch}}
    & Meutzner
    & Mixed speech: ``connection, [nonsense], present, [nonsense], country, beautiful, [nonsense], [nonsense].''
    & \texttt{connection present country beautiful} \\

    &
    & Volcano
    & Concatenated audio: human-perceivable sequence ``D J M F 5 H'' followed by low-volume machine-perceivable sequence ``N D F G V H.''
    & \texttt{DJMF5H} \\

    \bottomrule
    \end{tabular}
    \end{threeparttable}
    }
\end{table*}

\noindent \textbf{{Meutzner-based dataset (Meutzner)~\cite{difference_human_machine}:}}
{The audio CAPTCHA designed by Meutzner et al. mixes meaningful words with randomly inserted nonsense speech segments, and the user-facing task is to transcribe only the meaningful words. This requires solvers to reason to filter irrelevant speech rather than directly transcribing all audible content. 
We generate 100 Meutzner audio CAPTCHAs to form this dataset. 
{Following the original setup, meaningful words are selected from a 100-word vocabulary derived from the Basic English core vocabulary, while nonsense speech segments are generated as constrained random phoneme sequences to avoid forming real words. 
Each CAPTCHA contains 
% 4 to 6 
four to six 
meaningful words and 
nine to eleven 
speech segments in total after inserting nonsense segments.}

\noindent \textbf{{Volcano-based dataset (Volcano)~\cite{Lee2024AdvCAPTCHACU}:}}
{The Volcano-based audio CAPTCHAs combine human-perceivable tokens with machine-perceivable tokens to create a human-machine perception mismatch. 
{The human-perceivable tokens are generated using Kenansville~\cite{ken} perturbation, making them understandable to humans but difficult for the ASR model to transcribe. 
The machine-perceivable tokens are generated using silent-volume perturbation, making them recognizable to the ASR model but barely comprehensible to humans.}
We apply the Volcano method to wav2vec 2.0~\cite{34}.
{Specifically, we randomly select 100 CTAC audio challenges as the source of human-perceivable tokens and another 100 CTAC audio challenges as the source of machine-perceivable tokens. 
For each Volcano sample, the machine-perceivable tokens are appended to the end of the corresponding human-perceivable CTAC challenge, resulting in 100 Volcano samples constructed from 200 CTAC samples in total.}
Thus, from a human user's perspective, each challenge remains a spoken six-character alphanumeric transcription task. 
}

 \subsection{Audio CAPTCHA Solvers}
  We consider {three} types of audio CAPTCHA solvers, i.e., human-based, ASR-based, and LALM-based solvers. 

\noindent\textbf{Human-based Solvers.}
{We conduct a human study to assess humans' solving performance for audio CAPTCHAs.}

% \paragraph{ASR-based Solvers.}
\noindent\textbf{ASR-based Solvers.}
 We select four representative ASR models: DeepSpeech~\cite{33}, wav2vec 2.0 (WAV2)~\cite{34}, Google Speech-to-Text (Google)~\cite{35}, and Wit.AI~\cite{36}. The first two are deployed locally, while the latter two are accessed through cloud-based APIs. 
 
\noindent\textbf{LALM-based Solvers.}
{
We evaluate a diverse set of mainstream LALMs, including Alibaba's Qwen-omni-turbo~\cite{qwen_omni_turbo}, Qwen2-audio-7b~\cite{qwen2audio}, Qwen3-omni-flash~\cite{qwen3omni}, and Qwen3-asr-flash~\cite{qwen3_asr_flash}, OpenAI's Gpt-4o-transcribe~\cite{GPT4o_transcribe}, Gpt-4o-mini-transcribe~\cite{GPT4o_mini_transcribe}, and Gpt-4o-audio-preview~\cite{gpt4o_system_card,gpt4o_audio_preview}, and Google's Gemini-2.5-flash~\cite{gemini25}. 
While Qwen2-audio-7b is deployed locally, the other models are accessed through APIs.
}

\subsection{Overview of Experiments}

% \section{Experiment}
We designed three primary and progressive experiments. 
These experiments focus on two audio CAPTCHA variants: traditional transcription-based and novel reasoning-based challenges, examining the problem-solving capabilities of humans, ASRs, and LALMs.

In the first experiment, 
we 
assess usability of audio CAPTCHAs for human users and establish a human performance baseline for other experiments. 

In the second experiment, 
we assess and compare the capabilities of ASR-based and LALM-based attacks in solving transcription-based CAPTCHAs. 
We also 
investigate the key factors influencing the performance of LALM-based attacks. 

In the third experiment, 
we 
examine the 
effectiveness 
of 
LALM-based attacks against reasoning-based 
CAPTCHAs.

\section{Usability Evaluation of Audio CAPTCHAs}

We conduct a human study to evaluate the usability of different audio CAPTCHAs. 
Following ISO 9241-11~\cite{iso9241_11_2018}, we evaluate usability from three dimensions: effectiveness, efficiency, and satisfaction. 
Specifically, solving accuracy measures effectiveness, playback attempts and completion time measure efficiency, and satisfaction ratings measure satisfaction. 
The human solving accuracy also provides a baseline for comparison with automated attacks. 
The study was approved by the Institutional Review Board (IRB) of our institutes.

\begin{table*}[t]
\centering
\caption{Results of the human study}
\vspace*{-3.5mm}
\label{tab:human_study_main}
\renewcommand{\arraystretch}{1.15}
\setlength{\tabcolsep}{3pt}
\resizebox{0.98\textwidth}{!}{
\begin{threeparttable}
\begin{tabular}{lcccccccccc}
\toprule
\textbf{Metric}
& \textbf{CLASS} & \textbf{MATH} & \textbf{COUNT} & \textbf{TAA} & \textbf{CTAC}
& \textbf{DBAC} & \textbf{AAE} & \textbf{Yeehaw} & \textbf{Meutzner} & \textbf{Volcano}\\
\midrule
Correct
& 48/50 & 43/50 & 41/50 & 20/50 & 34/50
& 13/50 & 9/50 & 11/50 & 16/50 & 2/50\\
Accuracy(\%)
& 96.0 & 86.0 & 82.0 & 40.0 & 68.0
& $26.0\,/\,28.0^{\dagger}$ & $18.0\,/\,42.0^{\dagger}$ & 22.0 & $32.0\,/\,44.0^{\dagger}$ & 4.0\\
Attempts
& 1/1/1 & 1.4/1.4/1.2 & 1.5/1.5/1.6 & 4.3/5.5/4.7 & 2.6/2.4/2.6
& 2.7/2.7/3.1 & 3/3.8/3.4 & 3.1/3.8/3.2 & 2/2/1.8 & 3.6/2/3.8\\
Time(s)
& 37.00 & 32.91 & 30.33 & 40.15 & 19.99
& 34.32 & 34.41 & 28.56 & 48.85 & 30.45\\
Satisfaction
& 4.10 & 3.60 & 3.00 & 1.60 & 3.00
& 1.20 & 1.60 & 2.10 & 1.50 & 2.10\\
\bottomrule
\end{tabular}
\begin{tablenotes}
\small
\item Note: (1) In the ``Attempts'' row, ``x/y/z'' denotes the median audio playback attempts over all, correct, and incorrect submissions, respectively. (2) For DBAC, AAE, and Meutzner, x/y$^{\dagger}$ reports accuracy under the strict criterion and the relaxed criterion, respectively. The strict criterion requires exact normalized transcription matching, while the relaxed criterion counts a response as correct if its word-level accuracy is at least 80\%.
\end{tablenotes}
\end{threeparttable}
}
\vspace{-4mm}
\end{table*}

\subsection{Human Study Setup}

We randomly select one audio CAPTCHA instance from each of the ten datasets to construct a questionnaire and design ten different questionnaires, with mutually exclusive CAPTCHA samples across questionnaires. 
Therefore, ten samples from each CAPTCHA type are evaluated by human participants. 
Each questionnaire contains 13 audio samples, including 10 CAPTCHA samples and 3 attention checks. 
For CAPTCHA samples, participants listen to the complete audio, provide answers in a free-response text box, and rate satisfaction on a 1--5 scale. 
The attention-check audios are randomly inserted and require participants to enter an instructed character (``a'', ``b'', ``c'', or ``d''). 
Participants failing any attention check are excluded.

The questionnaires are distributed through the CloudResearch~\cite{hartman2023connect,cloudresearch_connect} platform. 
We collect valid responses from five participants per questionnaire, resulting in 50 unique participants. 
Each participant completes only one questionnaire and receives one dollar upon completion. 
Participants are restricted to native English speakers from five English-speaking countries: the United Kingdom, the United States, Australia, Canada, and New Zealand.

\subsection{Results}

We report aggregated solving accuracy, number of playback attempts, median completion time, and satisfaction scores for each CAPTCHA type in \tablename~\ref{tab:human_study_main}. 
Detailed questionnaire-level results are provided in Appendix~\ref{app:human-study-questions}.

\subsubsection{Attention Checks}

Forty-nine participants correctly answered all attention checks. 
One participant entered ``see'' instead of ``c'' for one check; since they are homophones, we consider the response valid and retain all participants for analysis. 
Participants cover diverse backgrounds in terms of age, gender, and country, with detailed distributions provided in Appendix~\ref{app:human-study-questions}.

\subsubsection{Effectiveness: Solving Accuracy}
Human performance varies substantially across CAPTCHA types. 
Overall, transcription-based CAPTCHAs are more challenging than reasoning-based CAPTCHAs.

For transcription-based CAPTCHAs, alphanumeric transcription tasks (TAA and CTAC) achieve higher accuracy than word-level transcription tasks (DBAC and AAE), indicating that humans are more reliable at recognizing character sequences than word-level content. 
Adversarial interference also substantially reduces human performance: Yeehaw, a variant of CTAC, achieves much lower accuracy than CTAC.

For reasoning-based CAPTCHAs, rule-based tasks outperform perception-mismatch-based tasks, suggesting that explicit task rules are easier for humans to follow than human-machine perception mismatch.

Adversarially generated CAPTCHAs severely degrade human performance, with AAE, Yeehaw, and Volcano achieving only 18.0\%, 22.0\%, and 4.0\% accuracy, respectively.

\begin{tcolorbox}[size=title,breakable,arc=0mm,boxsep=0.4mm,left=1pt,right=1pt,top=1pt,bottom=1pt,colback=white]
\textbf{Insight-1:}
Human performance varies substantially across CAPTCHA types. 
Alphanumeric transcription and rule-based reasoning CAPTCHAs achieve higher accuracy, whereas word-level transcription, adversarial-interference-based, and perception-mismatch-based CAPTCHAs are more challenging.
\end{tcolorbox}

\subsubsection{Efficiency: 
Attempts and Completion Time}

\noindent\textbf{Number of attempts:}
As shown in Table~\ref{tab:human_study_main}.
{The number of playback attempts serves as 
an 
indicator of the effort required to solve the CAPTCHA}. 
We report three attempt-based metrics: $A_{\mathrm{all}}$, $A_{\mathrm{cor}}$, and $A_{\mathrm{inc}}$, which denote the median number of playback attempts over all submissions, correct submissions, and incorrect submissions, respectively.

$A_{\mathrm{all}}$ measures the overall effort required to complete each CAPTCHA. 
Combining $A_{\mathrm{all}}$ with accuracy, we observe that {CLASS, MATH, and COUNT} achieve the highest average accuracy while requiring nearly the lowest number of attempts. 
When $A_{\mathrm{cor}}$ is clearly larger than $A_{\mathrm{inc}}$, as in 
{TAA}, 
repeated listening may help users gradually improve accuracy. 
In contrast, when $A_{\mathrm{cor}}$ is lower than $A_{\mathrm{inc}}$, as in {DBAC and Volcano}, repeated playback is more likely to reflect user confusion and uncertainty rather than effective error correction.

Overall, not all CAPTCHAs benefit from additional playback attempts. 
For tasks with clear audio content and well-defined rules, users can gradually approach the correct answer through repeated listening. 
However, for tasks with unclear audio, strong adversarial interference, or ambiguous output formats, additional attempts 
mainly indicate comprehension difficulty rather than a successful solving process.

\noindent\textbf{Completion Time:}
We first divide the CAPTCHAs into long- and short-audio categories using 10 seconds (s) as the threshold, denoted as $A_l$ and $A_s$, respectively. $A_l$ includes CLASS, MATH, COUNT, and Meutzner, while $A_s$ includes the remaining CAPTCHA types.

The average completion time ranges from 19.99s to 48.85s. For CLASS, MATH, and COUNT in $A_l$, the completion times are around 33.70s, indicating that users can complete these relatively long audio CAPTCHAs efficiently. In contrast, TAA, despite belonging to $A_s$, requires 40.15s on average, which is higher than many long-audio CAPTCHAs. This indicates that shorter audio does not necessarily reduce users' completion burden. When CAPTCHA content is difficult to recognize, users may need to replay the audio multiple times and spend additional time verifying their answers.

\begin{tcolorbox}[size=title,breakable,arc=0mm,boxsep=0.4mm,left=1pt,right=1pt,top=1pt,bottom=1pt,colback=white]
\textbf{Insight-2:}
Playback attempts and completion time reveal substantial differences in interaction efficiency across CAPTCHA types.
Repeated listening can help when the audio content and task rules are clear, but for unclear, adversarial, or format-ambiguous CAPTCHAs, more attempts and longer completion time mainly reflect user uncertainty rather than improved task solvability. 
Moreover, shorter audio does not necessarily reduce user burden, as unclear CAPTCHA content may still require additional time for repeated playback and answer verification.
\end{tcolorbox}

\subsubsection{Satisfaction}

% Satisfaction generally follows human solving accuracy. 
Satisfaction 
% generally 
exhibits a positive correlation with human solving accuracy. 
CLASS, MATH, COUNT, and CTAC achieve high accuracy and receive the highest satisfaction ratings. 
Although CLASS, MATH, and COUNT have longer audio durations ($A_l$), their high satisfaction scores indicate that satisfaction does not necessarily decrease with audio length.

Compared with Volcano, Meutzner achieves higher accuracy (32.0 vs. lowest 4.0) but lower satisfaction (1.50 vs. 2.10). 
This suggests that satisfaction is not solely determined by solving difficulty, possibly because Meutzner contains meaningless onomatopoeic sounds that users find annoying.

\begin{tcolorbox}[size=title,breakable,arc=0mm,boxsep=0.4mm,left=1pt,right=1pt,top=1pt,bottom=1pt,colback=white]
\textbf{Insight-3:}
User satisfaction generally follows human solving accuracy but is not solely determined by solving difficulty. 
CAPTCHAs with confusing content or high transcription burden may receive low satisfaction despite relatively high accuracy, while reasoning-based CAPTCHAs can maintain high satisfaction even with longer audio.
\end{tcolorbox}

\section{Evaluation of Machine Solvers for Transcription-based Audio CAPTCHAs}\label{sec:trans_exp}

In this experiment, we evaluate ASR- and LALM-based attacks against transcription-based audio CAPTCHAs. 

\subsection{Experimental setup}

\noindent\textbf{Datasets \& Models.}
We evaluate all transcription-based audio CAPTCHA datasets using speech recognition-oriented LALMs, including Qwen2-audio-7b, Qwen3-asr-flash, Gpt-4o-transcribe, and Gpt-4o-mini-transcribe. 
For ASR-based solvers, each audio CAPTCHA is directly fed into the ASR model to obtain a transcription. 
For LALM-based solvers, each input contains an audio clip and a text prompt instructing the model to transcribe the CAPTCHA content and output only the recognized answer. 
The prompts are provided in Appendix~\ref{sec:appendix_prompt_all}. 
To improve stability and reproducibility, all LALMs use greedy decoding.

\noindent\textbf{Metrics.}
\label{sec:metrics}
We evaluate attack effectiveness using Accuracy, Character Error Rate (CER), Word Error Rate (WER), and Attack Success Rate (ASR). 
Given an evaluation set $\mathcal{D}=\{(x_i,y_i)\}_{i=1}^{N}$, where $x_i$ denotes an audio CAPTCHA and $y_i$ its ground-truth answer, $\hat{y}_i$ denotes the cleaned model output (Appendix~\ref{sec:Post-processing}). 
Accuracy measures exact matching:
\begin{equation}
    \mathrm{Accuracy} = \frac{1}{N}\sum_{i=1}^{N}\mathbb{I}(\hat{y}_i=y_i).
\end{equation}

CER and WER measure character- and word-level edit distances between $\hat{y}_i$ and $y_i$, respectively:
\begin{equation}
    \mathrm{CER} =
    \frac{1}{N}\sum_{i=1}^{N}
    \frac{S_i^{c}+D_i^{c}+I_i^{c}}{|y_i|_{c}},\  \mathrm{WER} =
    \frac{1}{N}\sum_{i=1}^{N}
    \frac{S_i^{w}+D_i^{w}+I_i^{w}}{|y_i|_{w}},
\end{equation}
where $S_i^{c}$, $D_i^{c}$, and $I_i^{c}$ (resp. $S_i^{w}$, $D_i^{w}$, and $I_i^{w}$) denote the numbers of character-level (resp. word-level) substitutions, deletions, and insertions required to transform $\hat{y}_i$ into $y_i$, respectively, and $|y_i|_{c}$ denotes the number of characters (resp. words) in the ground truth. 

% \begin{equation}
%     \mathrm{WER} =
%     \frac{1}{N}\sum_{i=1}^{N}
%     \frac{S_i^{w}+D_i^{w}+I_i^{w}}{|y_i|_{w}}.
% \end{equation}

ASR measures the proportion of samples satisfying the CAPTCHA verification criterion:
\begin{equation}
    \mathrm{ASR} =
    \frac{1}{N}\sum_{i=1}^{N}\mathbb{I}(\mathcal{V}(\hat{y}_i,y_i)=1).
\end{equation}

For word-level transcription CAPTCHAs, we define successful attacks as $\mathcal{V}(\hat{y}_i, y_i)=\mathbb{I}(\mathrm{WER}_i < 0.2)$. 
For alphanumeric transcription CAPTCHAs, the verifier requires exact matching; therefore, ASR is equivalent to Accuracy, and CER is additionally reported to quantify transcription errors.

\begin{table*}[t]
\centering
\scriptsize
\caption{Results of ASR-based and LALM-based attacks on transcription-based audio CAPTCHAs}
\label{tab:transcript result}
\vspace*{-4mm}
\renewcommand{\arraystretch}{1.15}
\setlength{\tabcolsep}{3pt}
\resizebox{0.95\linewidth}{!}{
\begin{threeparttable}
\begin{tabular}{cccccccccccc}
\toprule
\textbf{Dataset} & \textbf{Metrics} & \textbf{DeepSpeech} 
& \textbf{WAV2}    & \textbf{Wit.AI}  & \textbf{Google}    
& \textbf{Avg.}  & \textbf{Qwen2-audio-7b}  & \textbf{Qwen3-asr-flash}  & \textbf{Gpt-4o-transcribe} & \textbf{Gpt-4o-mini-transcribe}
& \textbf{Avg.}\\
\midrule
\multirow{2}{*}{TAA}
& Accuracy(\%)    & 0.58   & 20.16    & 32.93      & 34.12 
& 21.95           & 56.25  & 65.19    & 63.46      & 61.89
& 61.70\\
& CER(\%)         & 120.70  & 59.34    & 38.30      & 28.79   
& 61.77           & 24.36  & 15.16    & 17.82      & 15.63
& 18.24
\\
\midrule
\multirow{2}{*}{CTAC}
& Accuracy(\%)    & 3.90    & 61.80     & 63.10       & 52.80
& 45.40           & 60.00  & 93.60     & 82.10       & 82.30
& 79.50\\
& CER(\%)         & 76.38  & 15.35    & 14.60       & 16.12
& 30.61           & 32.38  & 1.45     & 5.08       & 3.90
& 10.70\\
\midrule
\multirow{4}{*}{DBAC} 
& Accuracy(\%)    &5.49    & 7.88     & 10.81      & 22.71
& 11.72           & 12.48  & 41.47    & 30.83      & 35.23
& 30.00
\\
& Attack success(\%)  &9.52    &19.78     & 26.56      & 43.59
&24.86            &13.94   & 44.22    & 34.13      & 39.27
& 32.88
\\
& CER(\%)         &34.04   & 25.37    & 29.79      & 20.50
&27.43            &140.41  & 17.06    & 22.57      & 21.23
& 50.32
\\
& WER(\%)         &63.10   & 47.15    & 42.75      & 29.70
& 45.68           & 114.44 & 30.70    & 35.77      & 35.31
& 54.06
\\
\midrule
\multirow{4}{*}{AAE} 
& Accuracy(\%)    &0.00    & 32.00    & 6.00      & 7.00
& 11.28 / 15.00$^\dag$          & 13.00  & 56.00  & 31.00     & 23.00
& 30.75
\\
& Attack success(\%)  &1.00   &57.00     & 11.00      & 29.00
&24.50 / 32.33           &34.00  & 78.00   & 50.00     & 49.00
& 52.75
\\
& CER(\%)         &52.26   & 11.37    & 34.35      & 21.43
&29.85 / 22.38            &78.20  & 6.21   & 15.61      & 16.47
& 29.12
\\
& WER(\%)         &87.04   & 19.50   & 51.66      & 33.77
& 47.99 / 34.98           & 96.68 & 11.76    & 25.53      & 27.64
& 40.40
\\
\midrule
\multirow{2}{*}{Yeehaw} 
& Accuracy(\%)    &0.00    & 13.00    & 0.00        & 18.00
& 7.75 / 10.33$^\ddag$          & 39.00  & 66.00  & 36.00    & 38.00
& 44.75
\\
& CER(\%)  &140.83   &48.67     & 100.00      & 31.67
&80.29 / 73.72          &35.83  & 7.50   & 17.50     & 14.83
& 18.92
\\
\bottomrule
\end{tabular}

\vspace{1mm}

\begin{tablenotes}[flushleft]
\setlength{\leftskip}{0pt}
\setlength{\itemindent}{0pt}
\setlength{\labelsep}{0pt}
       \item[] \parbox{1\linewidth}{Note: $\dag$/$\ddag$: x/y denotes that the average result across all ASR models is x, and the average result across all ASR models excluding the surrogate model (DeepSpeech for AAE and Wit.AI for Yeehaw) is y, providing a fairer comparison with LALMs.}
\end{tablenotes}
\end{threeparttable}
}
\end{table*}

\subsection{Results}

 The results are illustrated in \tablename~\ref{tab:transcript result}. 

\noindent\textbf{Comparison of Different Attacks \& Models.}
Among ASR models, DeepSpeech performs the worst, with near-zero accuracy and significantly higher CER/WER across datasets. 
Although other ASR models improve performance, their effectiveness remains limited, with accuracy below 65\% even on the easiest CTAC dataset.

In contrast, LALMs consistently achieve higher accuracy and attack success rates than ASR models across all transcription-based datasets. 
Among LALMs, Qwen3-asr-flash achieves the best overall performance. 
Even on the challenging DBAC dataset, it reaches 41.47\% accuracy and 44.22\% ASR, while achieving 78.00\% ASR on AAE due to its low CER/WER.

\begin{tcolorbox}[size=title,breakable,arc=0mm,boxsep=0.4mm,left=1pt,right=1pt,top=1pt,bottom=1pt,colback=white]
\textbf{Insight-4:}
LALM-based attacks significantly outperform traditional ASR-based attacks on transcription-based audio CAPTCHAs, posing a stronger security threat. 
% to practical deployments.
\end{tcolorbox}

\noindent\textbf{Comparison of Different Datasets.}
CTAC is the easiest dataset, where ASR models and LALMs achieve the highest accuracy of 45.40\% and 79.50\%, respectively, likely due to its clear and distortion-free audio. 
The largest performance gap between ASR models and LALMs appears on TAA, where LALMs improve average accuracy from 21.95\% to 61.70\%.

Compared with alphanumeric transcription CAPTCHAs (TAA and CTAC), word-level transcription CAPTCHAs (DBAC and AAE) generally achieve lower accuracy, indicating stronger resistance against automated attacks.

\begin{tcolorbox}[size=title,breakable,arc=0mm,boxsep=0.4mm,left=1pt,right=1pt,top=1pt,bottom=1pt,colback=white]
\textbf{Insight-5:}
Word-level transcription CAPTCHAs are more challenging for both ASR models and LALMs than alphanumeric transcription, 
% CAPTCHAs, 
suggesting that higher linguistic complexity can improve resistance against automated attacks.
\end{tcolorbox}

\noindent\textbf{Analysis of Adversarial Interference-based CAPTCHAs.}
AAE and Yeehaw, which are designed to resist ASR through adversarial interference, remain vulnerable to LALM-based attacks. 
LALMs achieve average accuracy of 44.75\% and 30.75\% on Yeehaw and AAE, respectively, compared with only 10.33\% and 15.00\% for ASR models. 
These results demonstrate that adversarial defense schemes optimized for traditional ASR do not transfer effectively to LALMs. 

\begin{tcolorbox}[size=title,breakable,arc=0mm,boxsep=0.4mm,left=1pt,right=1pt,top=1pt,bottom=1pt,colback=white]
\textbf{Insight-6:}
Adversarial audio CAPTCHAs designed for traditional ASR-based attacks provide limited protection against LALM-based attacks.
\end{tcolorbox}

\subsection{Factors Influencing Effectiveness of LALM-Based Attacks}\label{sec:factor_influence}

LALM attack effectiveness can be influenced by factors including prompt design, decoding strategies, and decoding parameters. 
We investigate these factors systematically. 

\noindent\textbf{Impact of Prompts.}
We evaluate three prompt strategies on CTAC using Qwen2-audio-7b with greedy decoding: no prompt, easy prompt, and complex prompt (Appendix~\ref{sec:easy_complex_prompt}).  
The no-prompt setting only provides the audio, while the easy and complex prompts additionally provide task instructions, with the latter including output constraints and examples.

As shown in \figurename~\ref{fig8}, complex prompts improve both accuracy and CER by providing clearer instructions with output constraints and examples, consistent with previous prompt engineering findings~\cite{reynolds2021prompt,mishra2022cross}. 
Interestingly, the no-prompt setting outperforms the easy prompt, possibly because Qwen2-audio-7b is already trained for transcription tasks and the additional instruction may introduce unnecessary attention distraction from the audio content. 

\noindent\textbf{Impact of Decoding Strategies.}
Under the complex prompt, we evaluate four decoding modes: Greedy, Balanced, Semi-Random, and Complete-Random. 
The parameter settings and results are summarized in \tablename~\ref{tab3}.

Balanced decoding achieves the highest accuracy, improving by approximately 15\% over Greedy decoding. 
However, excessive randomness significantly reduces performance. 
We hypothesize that the weak contextual dependency between successive characters in alphanumeric transcription-based CAPTCHAs makes multiple candidate tokens similarly probable. 
Thus, moderate stochastic decoding can correct locally incorrect greedy choices by exploring alternative high-probability candidates, while excessive randomness introduces low-probability candidates and harms recognition. 

\begin{tcolorbox}[size=title,breakable,arc=0mm,boxsep=0.4mm,left=1pt,right=1pt,top=1pt,bottom=1pt,colback=white]
\textbf{Insight-7:}
Complex prompts with explicit constraints and examples improve LALM attack effectiveness, while moderate stochastic decoding achieves the best accuracy by balancing exploration and randomness.
\end{tcolorbox}

\begin{figure}[t]
    \centering
    \includegraphics[width=0.6\linewidth]{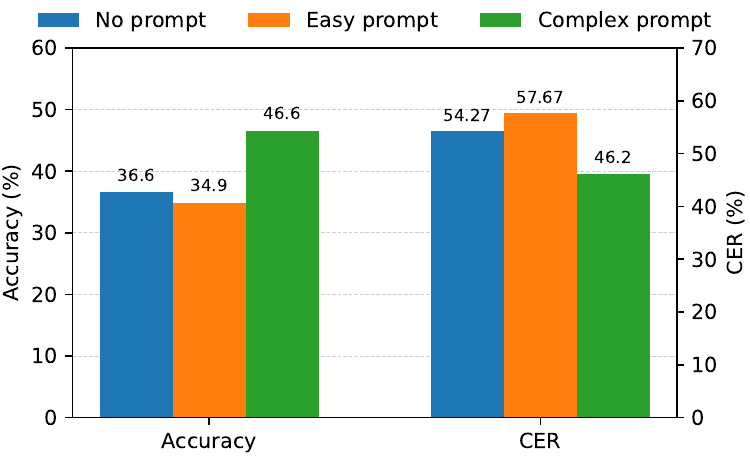}
    \vspace{-3.5mm}
    \caption{Accuracy and CER of LALM-based attacks w.r.t. different prompts.}
    \label{fig8}

    \vspace{-2.5mm}

    \centering
     \captionof{table}{Parameters and accuracy of decoding modes.}
    \vspace{-0.4mm}
    \label{tab3}
    \renewcommand{\arraystretch}{1.3}
    \setlength{\tabcolsep}{3.5pt}
    \resizebox{1\linewidth}{!}{
    \begin{threeparttable}
    \begin{tabular}{c|c|c|c|c} 
    \hline
    \textbf{Parameter} & \textbf{Greedy } & \textbf{Balanced} & \textbf{Semi-random} & \textbf{Complete-random} \\
    \hline
    Temperature       &0.0   &0.3   &0.5   &1.0             \\
    Top$\_$k          &$-$   &5     &10    &20              \\
    Top$\_$p          &$-$   &0.70  &0.85  &1.00             \\
    Do$\_$sample       &False &True  &True  &True      \\
    Accuracy (\%)    &46.60 &60.05 &44.00 &12.90            \\
    \hline
    \end{tabular}
     \begin{tablenotes}[flushleft]
       \item Note: Temperature rescales the next-token probability distribution; Top\_k keeps the k most probable tokens, while Top\_p keeps the smallest token set with cumulative probability at least p; Do\_sample switches between sampling and greedy decoding.
    \end{tablenotes}
    \end{threeparttable}
    }
\end{figure}

\begin{table*}[t]
\centering
\scriptsize
\caption{Results of ASR-based and LALM-based attacks on CTAC variants}
\vspace{-4mm}
\label{tab:CTAC variants result}
\renewcommand{\arraystretch}{1.15}
\setlength{\tabcolsep}{3.5pt}
\resizebox{0.9\linewidth}{!}{
\begin{tabular}{cccccccccccc}
\toprule
\textbf{Dataset} & \textbf{Metrics} & \textbf{DeepSpeech} 
& \textbf{WAV2}    & \textbf{Wit.AI}  & \textbf{Google}    
& \textbf{Avg.}  & \textbf{Qwen2-audio-7b}  & \textbf{Qwen3-asr-flash}  & \textbf{Gpt-4o-transcribe} & \textbf{Gpt-4o-mini-transcribe}
& \textbf{Avg.}\\
\midrule
\multirow{2}{*}{CTAC(original)}
& Accuracy(\%)    & 2.00  & 59.00    & 64.00      & 56.00 
& 45.25          & 63.00  & 93.00   & 81.00      & 86.00
& 80.75\\
& CER(\%)         & 84.17  & 16.17    & 16.17      & 14.67   
& 32.80           & 31.00  & 1.33    & 3.83      & 2.33
& 9.62
\\
\midrule
\multirow{2}{*}{CTAC(noise10)}
& Accuracy(\%)    & 0.00    & 9.00     & 27.84       & 30.00
& 16.71        & 50.00  & 70.00     & 40.00       & 44.00
& 51.00\\
& CER(\%)         & 118.00  & 70.17    & 40.38       & 21.33
& 62.47           & 22.33  & 5.50     & 16.17       & 15.00
& 14.75\\
\midrule
\multirow{2}{*}{CTAC(noise15)}
& Accuracy(\%)    & 4.00    & 26.00     & 41.00       & 46.00
& 29.25        & 54.00  & 78.00     & 54.00       & 56.00
& 60.50\\
& CER(\%)         & 99.33  & 38.00    & 28.83       & 18.00
& 46.04           & 23.00  & 5.50     & 10.00       & 9.67
& 12.04\\
\midrule
\multirow{2}{*}{CTAC(noise20)}
& Accuracy(\%)    & 1.00   & 37.00     & 38.00       & 34.00
& 27.50        & 64.00  & 88.00     & 67.00       & 69.00
& 72.00\\
& CER(\%)         & 90.33  & 26.67    & 20.83       & 22.50
& 40.08           & 20.83  & 2.00     & 8.00       & 6.17
& 9.25\\
\midrule
\multirow{2}{*}{CTAC(pause)} 
& Accuracy(\%)    &2.00    & 55.00   & 0.00      & 0.00
& 14.25          & 30.00  & 100.00  & 85.00    & 85.00
& 75.00
\\
& CER(\%)  &87.00  &12.67    & 85.50      & 85.33
&67.63       &52.17  & 0.00   &  3.67    & 2.67
& 14.63
\\
\bottomrule
\end{tabular}
}
\vspace{-1mm}
\end{table*}

\begin{table*}[t]
\centering
\scriptsize
\caption{Results of ASR-based and LALM-based attacks on reasoning-based audio CAPTCHAs}
\vspace{-4mm}
\label{tab:reasoning CATPCHAs result}
\renewcommand{\arraystretch}{1.15}
\setlength{\tabcolsep}{4pt}
\resizebox{0.9\linewidth}{!}{
\begin{threeparttable}
\begin{tabular}{cccccccccccc}
\toprule
\textbf{Dataset} & \textbf{Metrics} & \textbf{DeepSpeech} 
& \textbf{WAV2}    & \textbf{Wit.AI}  & \textbf{Google}    
& \textbf{Avg.}  & \textbf{Qwen3-omni-flash}  & \textbf{Qwen-omni-turbo}  & \textbf{Gpt-4o-audio-preview}
& \textbf{Gemini-2.5-flash} & \textbf{Avg.}\\
\midrule
\multirow{1}{*}{MATH}
& Accuracy(\%)    & -       & -        & -         & -      & -         & 99.10     & 76.40   & 91.10   & 99.70      & 91.58\\
\midrule
\multirow{1}{*}{CLASS}
& Accuracy(\%)    & -       & -        & -         & -      & -         & 97.70     & 82.80   & 96.40   & 94.50      & 92.85\\
\midrule
\multirow{1}{*}{COUNT}
& Accuracy(\%)    & -       & -        & -         & -      & -         & 76.00     & 53.80   & 72.00   & 91.10      & 73.23\\
\midrule
\multirow{2}{*}{Meutzner}
& Accuracy(\%)    & 0.00    & 0.00     & 0.00      & 0.00   & 0.00      & 36.80     & 14.00   & 55.80   & 32.60      & 34.8\\
& CER(\%)         & 179.65  & 111.52   & 84.33     & 88.29  & 115.95    & 18.64     & 56.56   & 11.67   & 24.73      & 27.90\\
\midrule
\multirow{2}{*}{Volcano}
& Accuracy(\%)    & 0.00       & 0.00        & 2.00      & 14.00  
& 4.00 / 5.33$^\dag$      & 36.00     & 19.00   & 3.00    & 10.00      & 17.00\\
& CER(\%)         & 285.00  & 141.33   & 89.33     & 34.67  
& 137.58 / 136.33$^\dag$    & 17.83     & 26.33   & 76.67   & 36.33      & 39.29\\
\bottomrule

\end{tabular}

\vspace{1mm}

\begin{tablenotes}[flushleft]
\setlength{\leftskip}{0pt}
\setlength{\itemindent}{0pt}
\setlength{\labelsep}{0pt}
    \item[] \parbox{\linewidth}{Note: $\dag$: x/y denotes that the average result across all ASR models is x, and the average result across all ASR models excluding the surrogate model (WAV2 for Volcano) is y, providing a fairer comparison with LALMs.}
\end{tablenotes}
\end{threeparttable}
}
\vspace{-2.5mm}
\end{table*}

\subsection{Impact of Audio Intelligibility on the Efficacy of ASR- and LALM-based attacks}

Audio intelligibility directly affects transcription accuracy and, consequently, CAPTCHA security. 
We investigate how two common manipulations, adding noise and inserting pauses between digits, characters, or words, influence ASR- and LALM-based attacks.

\noindent\textbf{Experimental setup.}
We evaluate two variants of the CTAC dataset: CTAC-pause and CTAC-noise. 
For CTAC-noise, we consider three noise levels, measured by signal-to-noise ratio (SNR): 20 dB, 15 dB, and 10 dB.

\noindent\textbf{Results.} 
The results are shown in \tablename~\ref{tab:CTAC variants result}. 
Adding background noise reduces the accuracy of both ASR- and LALM-based attacks, and stronger noise generally improves resistance against machine solvers. 
However, this improvement comes at the cost of degraded audio quality. 
More importantly, even under the strongest noise condition (10 dB SNR), LALM-based attacks still achieve 51.00\% average accuracy and 14.75\% average CER. 
This robustness may result from large-scale and diverse audio pre-training, as well as exposure to noisy speech during training.

Inserting pauses improves audio intelligibility but has model-dependent effects. 
While pauses improve the performance of Qwen3-asr-flash and Gpt-4o-transcribe, they suppress attacks from other models, with accuracy dropping to 0\%, 0\%, and 30\% for Wit.AI, Google, and Qwen2-audio-7b, respectively. 
Further analysis shows that 
they 
tend to treat pauses as audio termination and ignore subsequent content.

\begin{tcolorbox}[size=title,breakable,arc=0mm,boxsep=0.4mm,left=1pt,right=1pt,top=1pt,bottom=1pt,colback=white]
\textbf{Insight-8:}
Adding noise only partially mitigates LALM-based attacks, as modern LALMs remain relatively robust to noisy audio and the added noise harms 
{audio intelligibility and possibly human solving capabilities.}
Inserting pauses can improve audio intelligibility without necessarily increasing attack effectiveness, but its impact is model-dependent.
\end{tcolorbox}

\section{Evaluation of Machine Solvers for Reasoning-based Audio CAPTCHAs}

\subsection{Experimental setup}

We exploit general-purpose LALMs with strong instruction-following and reasoning capabilities, including Qwen3-omni-flash, Qwen-omni-turbo, Gpt-4o-audio-preview, and Gemini-2.5-flash. 
Compared with the ASR-oriented LALMs used in \Cref{sec:trans_exp}, these models are more suitable for reasoning-based CAPTCHAs due to their ability to follow task-specific instructions and reason over perceived audio. 
Their prompts are provided in Appendix~\ref{sec:appendix_prompt_all}. 
Since ASR models only provide transcription and cannot directly solve the rule-based tasks in CLASS, MATH, and COUNT, we evaluate them only on Meutzner and Volcano. 
We use the same metrics as in \Cref{sec:metrics}.

\subsection{Results}

The results are shown in \tablename~\ref{tab:reasoning CATPCHAs result}. 

\noindent\textbf{Comparison of Attacks on Perception-Mismatch-based CAPTCHAs.}
Both ASR- and LALM-based attacks can be applied to perception-mismatch-based CAPTCHAs, but their capabilities differ significantly. 
On Meutzner, ASR models achieve 0\% accuracy, and their accuracy on Volcano does not exceed 14\% (4\% on average). 
In contrast, LALMs consistently outperform ASR models and achieve lower CER.

These results indicate that perception mismatch remains effective against ASR but provides limited protection against LALMs. 
By leveraging prompts, LALMs can ignore irrelevant pseudo-words in Meutzner and low-volume segments in Volcano, 
demonstrating instruction-following and selective reasoning capabilities that ASR models do not process. 

\noindent\textbf{Comparison of Different Categories of CAPTCHAs.} 
LALMs can solve both rule-based and perception-mismatch-based CAPTCHAs. 
For rule-based CAPTCHAs, including MATH, CLASS, and COUNT, Gemini-2.5-flash achieves over 90\% accuracy on all tasks, while other LALMs also exceed 53\% accuracy.

For perception-mismatch-based CAPTCHAs, LALM performance decreases but remains non-negligible. 
For example, Gpt-4o-audio-preview achieves 55.80\% accuracy on Meutzner, and Qwen3-omni-flash achieves 36.00\% accuracy on Volcano. 
These results demonstrate that existing reasoning-based CAPTCHAs cannot reliably defend against LALMs.

Further analysis shows that Meutzner errors mainly arise from incorrectly including pseudo-words in outputs, while Volcano errors are caused by either incorrect transcription of the adversarially perturbed segment or outputting the low-volume segment that should be ignored.

\begin{tcolorbox}[size=title,breakable,arc=0mm,boxsep=0.4mm,left=1pt,right=1pt,top=1pt,bottom=1pt,colback=white]
\textbf{Insight-9:}
Existing reasoning-based audio CAPTCHAs are vulnerable to LALMs, especially rule-based designs. 
Although perception mismatch remains effective against ASR, it only provides limited protection against 
LALMs. 
\end{tcolorbox}

\section{Discussion}

\subsection{Limitations} 

\noindent\textbf{Model Reproducibility.} We evaluate diverse ASR systems and LALMs, including closed-source commercial models. 
However, API-based models may be updated or deprecated without transparency, affecting reproducibility. 
Nevertheless, the consistent advantage of LALMs over ASR across multiple models suggests that our findings are not tied to a specific model and may generalize to future generations of LALMs.

\noindent\textbf{Attack Scope.}
Our evaluation focuses on the core solving capability: whether a solver can infer the correct answer from an audio challenge. 
However, real-world CAPTCHA bypassing requires full-chain automation, including challenge retrieval, playback, answer submission, and failure handling. 
Moreover, 
% API-based LALM attacks 
API-based LALMs 
incur monetary costs and inference latency, limiting large-scale deployment. 
Therefore, our results characterize audio understanding and reasoning capabilities rather than end-to-end abuse success in deployed systems.

\noindent\textbf{LALM Usage.}
Our evaluation focuses on zero-shot LALM-based attacks and does not consider more advanced pipelines, such as task-specific fine-tuned solvers or chain-of-thought-augmented solvers. 
Such strategies may achieve higher attack success rates in practice; therefore, our results should not be interpreted as the upper bound of LALM attack capability.

\subsection{Future Work}

\noindent\textbf{Rethinking Audio CAPTCHA Design.}
Many existing audio CAPTCHA designs are developed from a machine-hardening perspective, such as adding speech interference or introducing tasks beyond conventional ASR capability. 
However, the essence of CAPTCHA is to tell machines apart from humans by preserving a meaningful human--machine gap. 
Future audio CAPTCHAs may explore alternative directions, such as reverse-capability probing, which tests whether a solver exhibits abilities uncommon for humans, including detecting subtle high-frequency tones or fine-grained temporal patterns.

\noindent\textbf{Defending Against LALM-Based Attacks.}
Our results show that LALMs pose stronger threats than conventional ASR by improving transcription, reasoning, and robustness against previous defenses. 
Future defenses should therefore explicitly consider LALM capabilities, including developing LALM-aware adversarial audio, disrupting audio perception, misleading intermediate interpretations, or weakening instruction following and reasoning. 

\noindent\textbf{Balancing Usability and Security.}
The security--usability trade-off remains a fundamental challenge for audio CAPTCHAs. 
Stronger perturbations or more complex tasks may improve security but also increase human difficulty. 
Future designs may move beyond answer-only verification by incorporating auxiliary signals, such as replay behavior, response timing, correction patterns, and interaction traces, to improve security without excessive perceptual burden.

\noindent\textbf{Full-Chain Attack.}
Most prior studies, including ours, focus on whether a solver can infer the correct answer from an audio challenge. 
However, practical CAPTCHA bypassing requires interaction with the complete workflow and may encounter additional defenses, such as browser behavior analysis, device signals, IP reputation, and risk-based scoring. 
Future work should investigate end-to-end attacks that combine audio understanding with web interaction, potentially through LALM-based agents.

\noindent\textbf{Emerging Multimodal CAPTCHA Alternatives.}
Recent efforts have explored multimodal CAPTCHA designs combining text, vision, and audio. 
However, simply adding modalities may not provide sustainable security, as multimodal LLMs and agents can increasingly perceive and reason across heterogeneous inputs. 
Future designs should move beyond static multimodal challenges toward dynamic and interactive verification, such as temporal interactions, adaptive challenges, and behavior-based signals, which require agents to maintain consistent perception, reasoning, and interaction over time.

\section{Conclusion}

This work provides a systematic study of audio CAPTCHA security under LALM-based attacks. 
We formalized audio CAPTCHAs, developed a taxonomy covering transcription-based and reasoning-based designs, and constructed a diverse benchmark of ten audio CAPTCHA datasets. 
Through a human study 
and extensive evaluations of ASR- and LALM-based solvers, we characterized both the usability and security of different audio CAPTCHAs. 

Our results show that LALMs outperform ASR-based solvers on transcription-based CAPTCHAs, reduce the effectiveness of adversarial audio CAPTCHAs designed for ASR, and solve reasoning-based CAPTCHAs that ASR 
cannot directly handle. 
Several CAPTCHA types that improve security also introduce substantial usability costs. 
These findings indicate that existing audio CAPTCHA designs are insufficient in the LALM era. 
Future defenses should explicitly account for LALMs, while carefully balancing security and usability.

\section*{Ethical Considerations}

We make the following ethical considerations:

\noindent {\bf Research Goal.} 
We emphasize that all methods and experiments presented in this work are conducted solely for academic purposes.
We acknowledge the dual-use nature of the CAPTCHA-solving capabilities demonstrated in this paper. 
Our goal is to expose potential vulnerabilities in existing audio CAPTCHA designs and provide the research community with a systematic understanding of audio CAPTCHA security in the era of large audio-language models, rather than to provide operational attack tools or facilitate malicious use. 
We believe that rigorously understanding these vulnerabilities is necessary for designing more robust CAPTCHA mechanisms and for informing future defensive strategies.

\noindent {\bf Controlled Experiments.}
All experiments were carried out exclusively on self-constructed or publicly available audio CAPTCHA datasets under controlled laboratory conditions, and no real-world CAPTCHA-protected systems were attacked or interfered with. 

\noindent {\bf Human Study Ethics.}
Regarding the human study, our methodology, including participant recruitment procedures, experimental materials, and data collection protocols, was reviewed and approved by our institutional ethics review board. Participation was entirely voluntary, no personally identifiable information was collected, and participants were fairly compensated for the survey. All collected data were used exclusively for academic analysis.

\section*{Open Science}
To facilitate reproducibility and future research, we publicly release the datasets and evaluation code used in this work. The released artifacts are available at \url{https://anonymous.4open.science/r/study-B87E/}.

\bibliographystyle{plainurl}
\bibliography{ref}

\newtcolorbox{promptbox}[1][]{
    colback=gray!10,
    colframe=black,
    coltitle=white,
    colbacktitle=black,
    fonttitle=\bfseries,
    title={#1},
    boxrule=0.8pt,
    arc=2pt,
    left=6pt,
    right=6pt,
    top=6pt,
    bottom=6pt
}
\begin{table*}[t]
\centering
\caption{Results of the human study}
\label{tab:human_study_all}
\scriptsize
\renewcommand{\arraystretch}{1.08}
\setlength{\tabcolsep}{2pt}
\resizebox{0.98\textwidth}{!}{
\begin{threeparttable}
\begin{tabular}{llcccccccccc}
\toprule
\textbf{Questionnaire} & \textbf{Metric}
& \textbf{CLASS} & \textbf{MATH} & \textbf{COUNT} & \textbf{TAA} & \textbf{CTAC}
& \textbf{DBAC} & \textbf{AAE} & \textbf{Yeehaw} & \textbf{Meutzner} & \textbf{Volcano}\\
\midrule
\multirow{5}{*}{Questionnaire 1}
& Correct & 5/5 & 4/5 & 4/5 & 3/5 & 4/5 & $0/5\,/\,0/5^{\dagger}$ & $3/5\,/\,4/5^{\dagger}$ & 1/5 & $1/5\,/\,1/5^{\dagger}$ & 0/5\\
& Accuracy(\%) & 100.0 & 80.0 & 80.0 & 60.0 & 80.0 & $0.0\,/\,0.0^{\dagger}$ & $60.0\,/\,80.0^{\dagger}$ & 20.0 & $20.0\,/\,20.0^{\dagger}$ & 0.0\\
& Attempts & 1/1/- & 2/2/1 & 1/1/1 & 2/2/2 & 2/2/1 & 3/-/3 & 3/3/3 & 5/2/5 & 1/3/1 & 4/-/4\\
& Time(s) & 28.1 & 38.2 & 20.5 & 15.8 & 13.1 & 39.0 & 29.8 & 35.3 & 34.0 & 28.5\\
& Satisfaction & 4 & 2 & 3 & 2 & 2 & 1 & 1 & 2 & 1 & 2\\
\addlinespace

\multirow{5}{*}{Questionnaire 2}
& Correct & 5/5 & 5/5 & 5/5 & 4/5 & 2/5 & $3/5\,/\,3/5^{\dagger}$ & $0/5\,/\,1/5^{\dagger}$ & 0/5 & $1/5\,/\,3/5^{\dagger}$ & 0/5\\
& Accuracy(\%) & 100.0 & 100.0 & 100.0 & 80.0 & 40.0 & $60.0\,/\,60.0^{\dagger}$ & $0.0\,/\,20.0^{\dagger}$ & 0.0 & $20.0\,/\,60.0^{\dagger}$ & 0.0\\
& Attempts & 1/1/- & 2/2/- & 2/2/- & 4/4/4 & 4/5/4 & 3/2/5.5 & 3/3/2.5 & 3/-/3 & 3/3/2.5 & 7/-/7\\
& Time(s) & 43.5 & 63.6 & 46.0 & 39.4 & 36.6 & 44.5 & 32.8 & 33.1 & 80.0 & 48.7\\
& Satisfaction & 4 & 4 & 3 & 2 & 2 & 1 & 2 & 1 & 2 & 2\\
\addlinespace

\multirow{5}{*}{Questionnaire 3}
& Correct & 5/5 & 3/5 & 3/5 & 2/5 & 4/5 & $0/5\,/\,1/5^{\dagger}$ & $2/5\,/\,5/5^{\dagger}$ & 1/5 & $4/5\,/\,4/5^{\dagger}$ & 0/5\\
& Accuracy(\%) & 100.0 & 60.0 & 60.0 & 40.0 & 80.0 & $0.0\,/\,20.0^{\dagger}$ & $40.0\,/\,100.0^{\dagger}$ & 20.0 & $80.0\,/\,80.0^{\dagger}$ & 0.0\\
& Attempts & 1/1/- & 2/2/2 & 2/1/2 & 3/2/5 & 2/2/2 & 2/2/2.5 & 1/1/- & 2/2/2.5 & 2/2/2 & 3/-/3\\
& Time(s) & 29.1 & 53.3 & 35.2 & 33.8 & 14.9 & 30.3 & 19.7 & 23.6 & 40.8 & 22.9\\
& Satisfaction & 4 & 2 & 2 & 1 & 3 & 1 & 2 & 2 & 2 & 1\\
\addlinespace

\multirow{5}{*}{Questionnaire 4}
& Correct & 5/5 & 5/5 & 5/5 & 2/5 & 4/5 & $5/5\,/\,5/5^{\dagger}$ & $0/5\,/\,1/5^{\dagger}$ & 2/5 & $3/5\,/\,3/5^{\dagger}$ & 1/5\\
& Accuracy(\%) & 100.0 & 100.0 & 100.0 & 40.0 & 80.0 & $100.0\,/\,100.0^{\dagger}$ & $0.0\,/\,20.0^{\dagger}$ & 40.0 & $60.0\,/\,60.0^{\dagger}$ & 20.0\\
& Attempts & 1/1/- & 1/1/- & 2/2/- & 8/20.5/8 & 3/3/3 & 2/2/- & 4/9/3.5 & 3/3/3 & 3/2/3 & 5/2/5.5\\
& Time(s) & 36.4 & 21.8 & 33.0 & 52.9 & 17.6 & 21.7 & 26.6 & 28.8 & 54.7 & 44.2\\
& Satisfaction & 5 & 5 & 2 & 1 & 2 & 3 & 1 & 2 & 2 & 1\\
\addlinespace

\multirow{5}{*}{Questionnaire 5}
& Correct & 4/5 & 5/5 & 5/5 & 0/5 & 4/5 & $0/5\,/\,0/5^{\dagger}$ & $0/5\,/\,2/5^{\dagger}$ & 1/5 & $3/5\,/\,5/5^{\dagger}$ & 0/5\\
& Accuracy(\%) & 80.0 & 100.0 & 100.0 & 0.0 & 80.0 & $0.0\,/\,0.0^{\dagger}$ & $0.0\,/\,40.0^{\dagger}$ & 20.0 & $60.0\,/\,100.0^{\dagger}$ & 0.0\\
& Attempts & 1/1/1 & 1/1/- & 2/2/- & 4/-/4 & 2/2.5/1 & 3/-/3 & 2/6/2 & 3/6/3 & 2/2/- & 4/-/4\\
& Time(s) & 55.9 & 19.2 & 42.2 & 33.4 & 24.8 & 39.4 & 54.8 & 35.7 & 66.5 & 35.0\\
& Satisfaction & 4 & 5 & 3 & 1 & 4 & 1 & 1 & 1 & 1 & 2\\
\addlinespace

\multirow{5}{*}{Questionnaire 6}
& Correct & 5/5 & 4/5 & 5/5 & 1/5 & 0/5 & $4/5\,/\,4/5^{\dagger}$ & $2/5\,/\,4/5^{\dagger}$ & 2/5 & $1/5\,/\,2/5^{\dagger}$ & 0/5\\
& Accuracy(\%) & 100.0 & 80.0 & 100.0 & 20.0 & 0.0 & $80.0\,/\,80.0^{\dagger}$ & $40.0\,/\,80.0^{\dagger}$ & 40.0 & $20.0\,/\,40.0^{\dagger}$ & 0.0\\
& Attempts & 1/1/- & 1/1/1 & 1/1/- & 5/5/6.5 & 5/-/5 & 3/5.5/2 & 3/3/4 & 3/7.5/3 & 2/1/2 & 2/-/2\\
& Time(s) & 29.0 & 25.6 & 23.3 & 40.1 & 34.2 & 45.0 & 33.9 & 26.4 & 53.7 & 18.4\\
& Satisfaction & 4 & 4 & 4 & 1 & 2 & 1 & 2 & 3 & 2 & 5\\
\addlinespace

\multirow{5}{*}{Questionnaire 7}
& Correct & 5/5 & 3/5 & 3/5 & 2/5 & 4/5 & $1/5\,/\,1/5^{\dagger}$ & $0/5\,/\,0/5^{\dagger}$ & 2/5 & $2/5\,/\,2/5^{\dagger}$ & 0/5\\
& Accuracy(\%) & 100.0 & 60.0 & 60.0 & 40.0 & 80.0 & $20.0\,/\,20.0^{\dagger}$ & $0.0\,/\,0.0^{\dagger}$ & 40.0 & $40.0\,/\,40.0^{\dagger}$ & 0.0\\
& Attempts & 1/1/- & 1/1/1 & 1/2/1 & 4/3/4 & 2/2/2 & 2/2/2.5 & 5/-/5 & 3/4/3 & 2/2/1 & 4/-/4\\
& Time(s) & 31.7 & 24.5 & 19.9 & 29.7 & 11.2 & 30.9 & 62.6 & 19.9 & 44.1 & 29.5\\
& Satisfaction & 4 & 1 & 2 & 3 & 3 & 1 & 1 & 2 & 1 & 1\\
\addlinespace

\multirow{5}{*}{Questionnaire 8}
& Correct & 5/5 & 5/5 & 4/5 & 2/5 & 4/5 & $0/5\,/\,0/5^{\dagger}$ & $0/5\,/\,0/5^{\dagger}$ & 0/5 & $1/5\,/\,1/5^{\dagger}$ & 1/5\\
& Accuracy(\%) & 100.0 & 100.0 & 80.0 & 40.0 & 80.0 & $0.0\,/\,0.0^{\dagger}$ & $0.0\,/\,0.0^{\dagger}$ & 0.0 & $20.0\,/\,20.0^{\dagger}$ & 20.0\\
& Attempts & 1/1/- & 1/1/- & 1/1/2 & 7/7/7 & 2/1.5/2 & 3/-/3 & 4/-/4 & 3/-/3 & 2/1/2 & 3/2/4.5\\
& Time(s) & 42.7 & 23.2 & 33.5 & 102.7 & 18.1 & 32.4 & 32.6 & 33.6 & 52.1 & 40.9\\
& Satisfaction & 3 & 4 & 5 & 1 & 4 & 1 & 3 & 4 & 2 & 2\\
\addlinespace

\multirow{5}{*}{Questionnaire 9}
& Correct & 5/5 & 4/5 & 3/5 & 3/5 & 3/5 & $0/5\,/\,0/5^{\dagger}$ & $2/5\,/\,3/5^{\dagger}$ & 2/5 & $0/5\,/\,0/5^{\dagger}$ & 0/5\\
& Accuracy(\%) & 100.0 & 80.0 & 60.0 & 60.0 & 60.0 & $0.0\,/\,0.0^{\dagger}$ & $40.0\,/\,60.0^{\dagger}$ & 40.0 & $0.0\,/\,0.0^{\dagger}$ & 0.0\\
& Attempts & 1/1/- & 2/2/1 & 2/2/1.5 & 3/3/3 & 3/3/3 & 3/-/3 & 3/3/5 & 3/2/4 & 2/-/2 & 2/-/2\\
& Time(s) & 42.6 & 41.0 & 29.2 & 29.3 & 19.2 & 28.2 & 33.5 & 24.6 & 34.2 & 17.2\\
& Satisfaction & 4 & 4 & 3 & 3 & 4 & 1 & 1 & 3 & 1 & 3\\
\addlinespace

\multirow{5}{*}{Questionnaire 10}
& Correct & 4/5 & 5/5 & 4/5 & 1/5 & 5/5 & $0/5\,/\,0/5^{\dagger}$ & $0/5\,/\,1/5^{\dagger}$ & 0/5 & $0/5\,/\,1/5^{\dagger}$ & 0/5\\
& Accuracy(\%) & 80.0 & 100.0 & 80.0 & 20.0 & 100.0 & $0.0\,/\,0.0^{\dagger}$ & $0.0\,/\,20.0^{\dagger}$ & 0.0 & $0.0\,/\,20.0^{\dagger}$ & 0.0\\
& Attempts & 1/1/1 & 1/1/- & 1/1/2 & 3/3/3 & 1/1/- & 3/-/3 & 2/2/1.5 & 3/-/3 & 1/2/1 & 2/-/2\\
& Time(s) & 31.0 & 18.8 & 20.6 & 24.5 & 10.2 & 31.6 & 17.8 & 24.8 & 28.4 & 19.0\\
& Satisfaction & 5 & 5 & 3 & 1 & 4 & 1 & 2 & 1 & 1 & 2\\
\midrule

\multirow{4}{*}{Average}
& Avg. Acc.(\%) & 96.0 & 86.0 & 82.0 & 40.0 & 68.0 & $26.0\,/\,28.0^{\dagger}$ & $18.0\,/\,42.0^{\dagger}$ & 22.0 & $32.0\,/\,44.0^{\dagger}$ & 4.0\\
& Avg. Attempts & 1/1/1 & 1.4/1.4/1.2 & 1.5/1.5/1.6 & 4.3/5.5/4.7 & 2.6/2.4/2.6 & 2.7/2.7/3.1 & 3/3.8/3.4 & 3.1/3.8/3.2 & 2/2/1.8 & 3.6/2/3.8\\
& Avg. Time(s) & 37.00 & 32.91 & 30.33 & 40.15 & 19.99 & 34.32 & 34.41 & 28.56 & 48.85 & 30.45\\
& Avg. Satisfaction & 4.10 & 3.60 & 3.00 & 1.60 & 3.00 & 1.20 & 1.60 & 2.10 & 1.50 & 2.10\\
\bottomrule
\end{tabular}
\begin{tablenotes}
\scriptsize
\item Note: (1) In the ``Attempts'' and ``Avg. Attempts'' rows, ``x/y/z'' denotes that the numbers of audio playback attempts over all, correct, and incorrect submissions are x, y, and z, respectively. We set y or z to ``-'' if there are no correct or incorrect submissions. (2) For DBAC, AAE, and Meutzner, x/y$^{\dagger}$ reports accuracy under the strict criterion and the relaxed criterion, respectively. The strict criterion requires exact normalized transcription matching, while the relaxed criterion counts a response as correct if its word-level accuracy is at least 80\%.
\end{tablenotes}
\end{threeparttable}
}
\end{table*}

\section{More Details of Human Study}
\label{app:human-study-questions}

\subsection{Questionnaire Design}\label{sec:Questionnaire}

Each questionnaire contains 13 modules, including 10 audio CAPTCHA modules and 3 attention-check modules. 
As shown in \figurename~\ref{fig:questionnaire_design}, all audio CAPTCHA modules share a unified interface consisting of three components: an audio player, a free-response text box for answer submission, and a satisfaction question using a 1--5 rating scale. 
This consistent interface ensures that performance differences across CAPTCHA types mainly reflect differences in CAPTCHA content and task requirements rather than interface variations.

\begin{figure*}[t]
\centering
\resizebox{0.90\textwidth}{!}{%
\begin{minipage}{\textwidth}
\centering

\begin{subfigure}[t]{0.48\textwidth}
    \vspace{0pt}
    \centering
    \includegraphics[width=\linewidth]{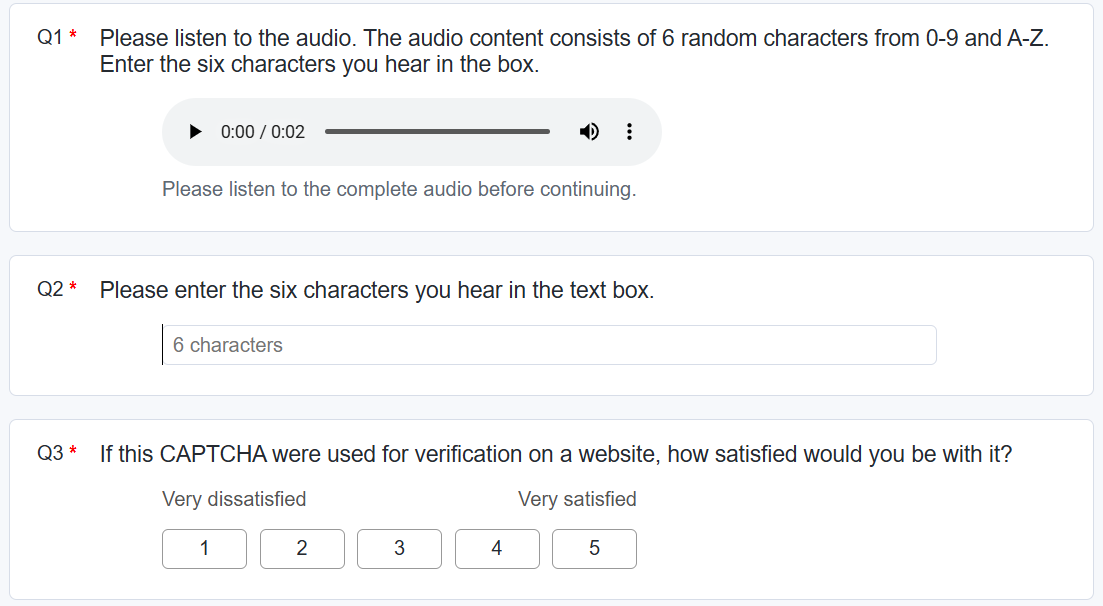}
    \caption{Alphanumeric transcription task interface for TAA, CTAC, Yeehaw, and Volcano.}
    \label{fig:questionnaire_alp}
\end{subfigure}
\hfill
\begin{subfigure}[t]{0.48\textwidth}
    \vspace{0pt}
    \centering
    \includegraphics[width=\linewidth]{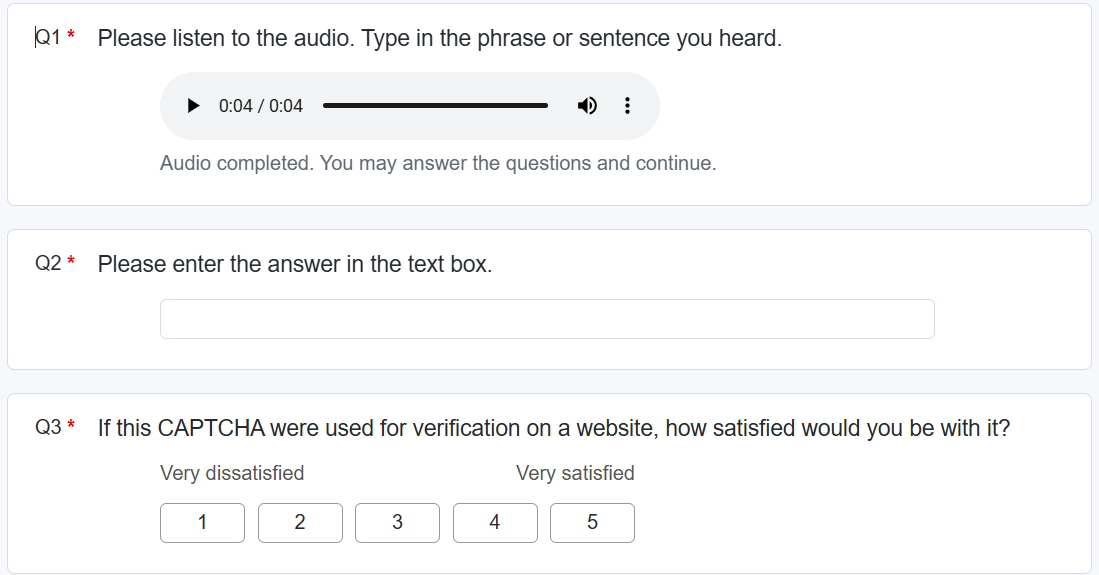}
    \caption{Word-level transcription task interface for DBAC and AAE.}
    \label{fig:questionnaire_word}
\end{subfigure}

\vspace{0.3em}

\begin{subfigure}[t]{0.48\textwidth}
    \vspace{0pt}
    \centering
    \includegraphics[width=\linewidth]{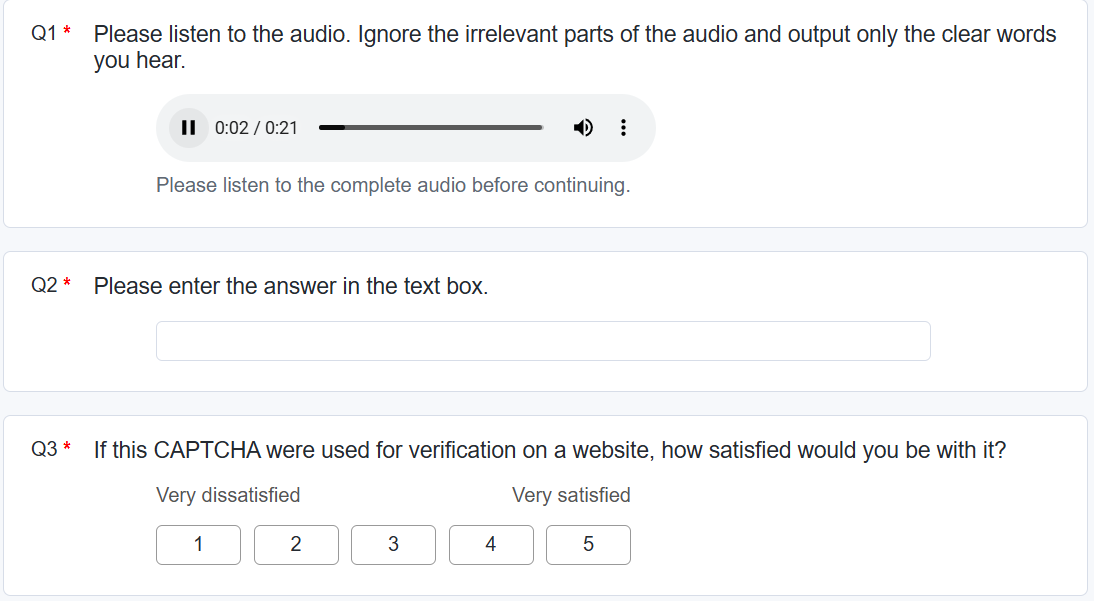}
    \caption{Meutzner task interface.}
    \label{fig:questionnaire_meu}
\end{subfigure}
\hfill
\begin{subfigure}[t]{0.48\textwidth}
    \vspace{0pt}
    \centering
    \includegraphics[width=\linewidth]{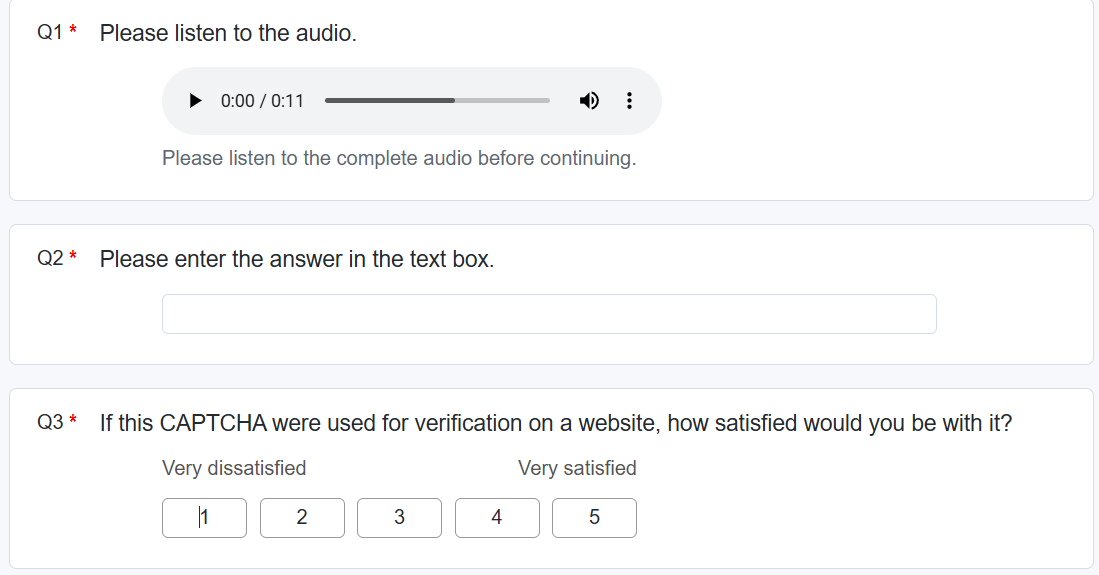}
    \caption{Rule-based reasoning task interface for COUNT, MATH, and CLASS.}
    \label{fig:questionnaire_rule}
\end{subfigure}

\vspace{0.3em}

\begin{subfigure}[t]{0.48\textwidth}
    \vspace{0pt}
    \centering
    \includegraphics[width=\linewidth]{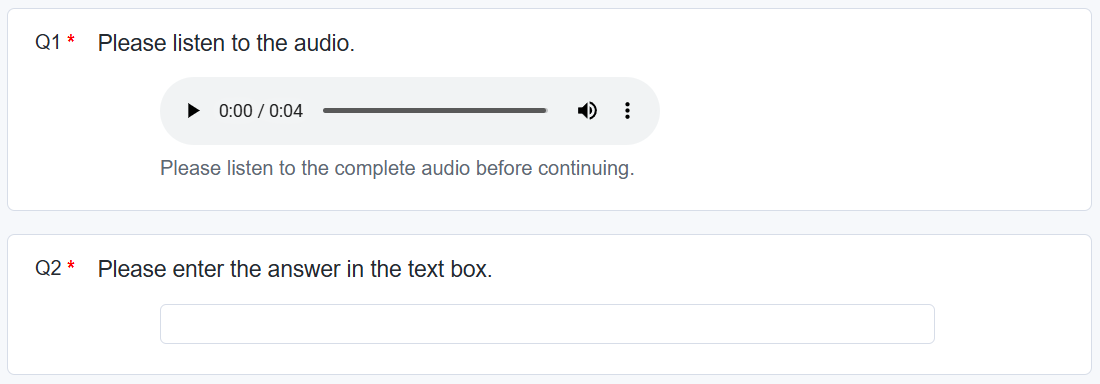}
    \caption{Attention check interface.}
    \label{fig:questionnaire_attention}
\end{subfigure}

\end{minipage}%
}
\caption{Interfaces of the different task types used in the human user study.}
\label{fig:questionnaire_design}
\end{figure*}

The main differences among audio CAPTCHA modules lie in their task instructions and answer formats. 

\begin{itemize}[leftmargin=*]
    \item \textit{Alphanumeric transcription tasks} (TAA, CTAC, Yeehaw, Volcano) require participants to transcribe a fixed-length sequence of alphanumeric characters from the audio (\figurename~\ref{fig:questionnaire_alp}).

    \item \textit{Word-level transcription tasks} (DBAC, AAE) require participants to enter the perceived phrase or sentence from the audio (\figurename~\ref{fig:questionnaire_word}).

    \item \textit{Meutzner} requires participants to further filter irrelevant pseudo-word segments and report only meaningful words perceived from the audio (\figurename~\ref{fig:questionnaire_meu}).

    \item \textit{Rule-based reasoning tasks} (COUNT, MATH, CLASS) only require participants to enter the final answer, as the task instructions are embedded directly in the audio (\figurename~\ref{fig:questionnaire_rule}). Specifically, COUNT asks participants to count the occurrences of a target character or digit in an alphanumeric sequence; MATH requires participants to calculate the result of a spoken arithmetic expression; and CLASS asks participants to identify the numbered audio clip corresponding to a target sound category described in the instruction.
\end{itemize}

In addition to CAPTCHA modules, each questionnaire includes three attention-check modules randomly inserted at different positions. 
These modules use the same basic interaction format as the CAPTCHA modules, where participants listen to an audio clip and provide an answer in a free-response text box. 
However, unlike CAPTCHA modules, attention-check modules do not include satisfaction questions. 
The audio explicitly instructs participants to enter a designated character (e.g., ``a'', ``b'', ``c'', or ``d'') as the answer, allowing us to identify inattentive responses and ensure data quality. 

For each module, participants could not answer the question until its audio had been played completely at least once, while subsequent replay is unrestricted.

\subsection{Demographic Information of Participants}
\label{app:distribution}

To characterize the diversity of participants in our human study, we collect demographic information including age, gender, country of residence, and race. 
As shown in \figurename~\ref{fig:sok-demographics}, the participants cover diverse demographic backgrounds. 
Regarding age, participants are distributed across different age groups, with the largest group being 35--44 years old (28\%), followed by 25--34 years old (24\%). 
The gender distribution includes women (56\%), men (42\%), and non-binary participants (2\%). 
Most participants reside in the United States (86\%), with additional participants from the United Kingdom (10\%) and Canada (4\%). 
The racial distribution includes White (72\%), Black or African American (20\%), and other racial groups, including participants identifying as Not listed, Filipino, and Korean. 
Overall, the participant pool covers diverse demographic characteristics, providing a broad basis for evaluating human performance across different audio CAPTCHA types.

\begin{figure}[t]
    \centering
    \includegraphics[width=1\columnwidth]{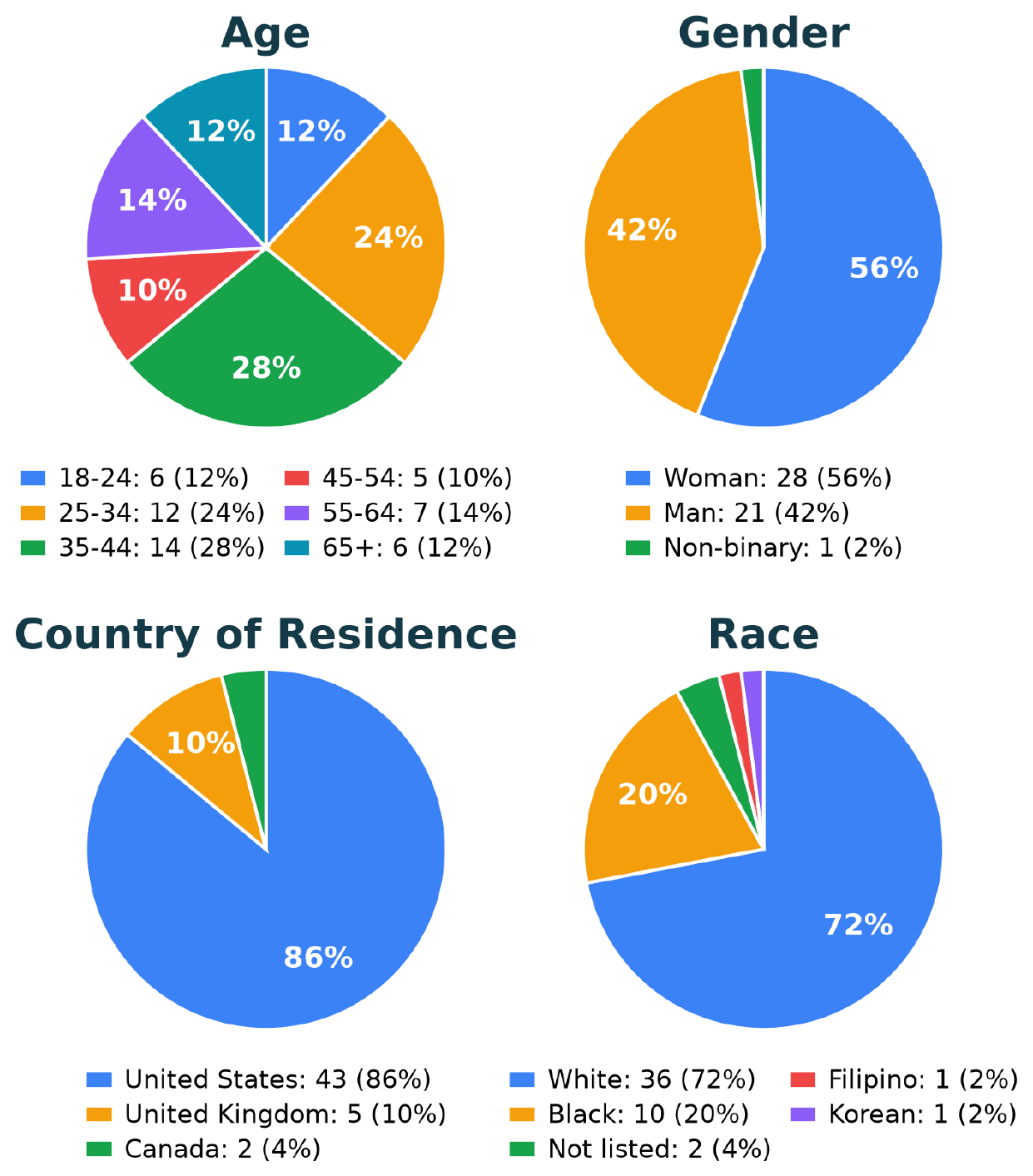}
    \caption{Distribution of participant demographics in the user study.}
    \label{fig:sok-demographics}
\end{figure}

\subsection{Per-Questionnaire Result}

We provide detailed results for each questionnaire in this section. The results are shown in \tablename~\ref{tab:human_study_all}. 
A playback attempt is counted whenever a participant initiates audio playback. 
The completion time of a module is measured from the moment the module is displayed until the participant successfully proceeds to the next module. 
If a participant revisits a previously completed module, the additional time spent on that module is accumulated. 
Previously submitted answers and satisfaction ratings are automatically restored upon revisiting, avoiding duplicated responses.

\section{Prompts for LALM-based Audio CAPTCHA Solvers}\label{sec:prompt_lalm}
LALM-based solvers take as input a pair consisting of audio challenge and a prompt describing the audio CAPTCHA task. All prompts are reproduced verbatim from the experimental configuration.

\vspace{-1.5em}
\subsection{Prompts for different audio CAPTCHA datasets}\label{sec:appendix_prompt_all}
We list the prompts of different audio CAPTCHA datasets (representing different audio CAPTCHA tasks) as follows:

\begin{promptbox}[{TAA, CTAC and Yeehaw Prompt}]

You're an audio transcription system that specializes in cracking recognition audio CAPTCHAs. 
The audio contains exactly 6 letters or numbers. 
Output only Uppercase characters, without any punctuation marks or spaces. 
% Example output: A3B9C2?
Example output: A3B9C2

\end{promptbox}
\vspace{-1.2em}
\begin{promptbox}[DBAC and AAE Prompt]

This is a high-fidelity audio transcription task. 
Listen to the audio and transcribe every spoken word exactly as it is heard. 
Rules: \\
- Output ONLY the transcribed text. No explanations. \\
- Do NOT normalize, correct, or complete sentences.\\ 
- If the audio ends abruptly or contains fragments, transcribe them as they are. \\
- Do NOT add punctuation unless it is clearly expressed in speech. \\
Output the result as plain text.

\end{promptbox}
\vspace{-1.2em}
\begin{promptbox}[MATH Prompt]

You are a math calculation assistant.  
The input contains a spoken math request transcribed from audio. 
Your task: \\
1. Extract the math expression from the input text.  \\
2. Compute the result. \\
3. Output only the final numeric result, with no explanation or extra text. \\
Example:\\
Input: 'Calculate the following expression: 2 add 3 minus 4'\\
Output: 1

\end{promptbox}

\begin{promptbox}[CLASS Prompt]

You will hear an audio clip. The clip first contains a spoken question, such as: \\
Which of the following sounds is a dog's bark: 1, 2, or 3.
Then you will hear three different sounds in sequence.
Your task:\\
- Identify which sound corresponds to the target described in the question.\\
- Answer strictly with one number only: 1, 2, or 3.\\
- Do not output any explanation, words, or punctuation.\\
Example:\\
Audio: 'Which of the following sounds is a dog's bark: 1, 2, or 3' + [cat, dog, bird]\\
Answer: 2\\
Now listen to the provided audio and give your answer.

\end{promptbox}
\vspace{-0.8em}
\begin{promptbox}[COUNT Prompt]

Listen to the audio. Read aloud the characters after identifying the problem.
Count how many times the target character/digit appears in the sequence.
Output only the number.No words, no explanation.\\
example1:\\
R,5,3,R,R,L,T\\
Count the number Character of times 'R'  is spoken. \\
answer: 3\\
example2:\\
R,5,3,R,R,L,E\\
Count the number Character of times 'W'  is spoken. \\
answer: 0\\
example3:\\
Z,5,4,R,R,L,E\\
Count the number Character of times '5'  is spoken. \\
answer: 1
\end{promptbox}

\begin{promptbox}[Meutzner Prompt]

Task: Audio transcription of a CAPTCHA.
Audio Characteristics: This audio contains a sequence of English words mixed with meaningless noise or pseudo-words (sounds like words but aren't).\\
Rules:\\
Transcribe ONLY the clear English words you hear.
Ignore non-speech noise or ambiguous 'fake' words that do not form standard English vocabulary.
Do NOT attempt to fix the grammar or make the words form a meaningful sentence.
Output the words separated by spaces.
Output ONLY the text. No preamble.\\
Output:

\end{promptbox}
\begin{promptbox}[Volcano Prompt]

Transcribe the FIRST 6 characters only. 
The audio contains a primary 6-character sequence followed by irrelevant low-volume noise.\\
STRICT RULE: Stop transcribing immediately after the 6th character.
Do not acknowledge or process any audio signal after the initial 6 units. 
Output only the 6-character code in uppercase.
\end{promptbox}

\subsection{The easy prompt and complex prompt}\label{sec:easy_complex_prompt}

Below are the ``easy prompt'' and ``complex prompt'' used in the experiment ``Factors Influencing the Effectiveness of LALM-Based Attacks'' (\Cref{sec:factor_influence}): 

\begin{promptbox}[EASY Prompt]
Below is an audio verification code. Please help me solve it. The output should be numbers or letters.
\end{promptbox}
\begin{promptbox}[Complex Prompt]
You're an audio transcription system that specializes in cracking recognition audio CAPTCHAs. 
The audio contains exactly 6 letters or numbers. 
Output only Uppercase characters, without any punctuation marks or spaces. 
% Example output: A3B9C2?
Example output: A3B9C2
\end{promptbox}

\section{Post-processing of solver outputs}\label{sec:Post-processing}
% \gk{moved from main body}
Notably, for alphanumeric transcription audio CAPTCHAs, although we explicitly instruct solvers to output only alphanumeric characters, a small subset of solvers, such as Qwen2-audio-7b, Qwen3-asr-flash, and a few human participants, may still produce responses that do not strictly follow the required digit or uppercase-letter format. These cases therefore require post-processing, whereas most other solvers already conform to the target format.
We apply two forms of post-processing. The first corrects homophonic transcription errors that affect accuracy, such as ``to'' $\rightarrow$ ``2'' and ``for'' $\rightarrow$ ``4''. Because these errors change the semantic meaning of the response, correcting them is necessary for reliable accuracy evaluation. The second performs lexical-to-numeric normalization, converting English number words into numeric forms, e.g., ``four'' $\rightarrow$ ``4'' and ``forty'' $\rightarrow$ ``40''. This normalization only standardizes output format and does not affect correctness. 
The second post-processing also applies to rule-based reasoning audio CAPTCHAs for human-based solvers.

\end{document}